\documentclass[prx,aps,physrev,reprint,groupedaddress,amsmath,amssymb]{revtex4-2}

\usepackage{graphicx}
\usepackage{hyperref}
\usepackage{bm}
\usepackage{multirow}
\usepackage{array}[=2016-10-06] 

\usepackage[dvipsnames]{xcolor}

\begin{document}


\title{
    Learning carries the bias of its physical implementation
    }


\author{Marcelo Guzman}
\email[]{marcelo.guzman@phys.ens.psl.eu}
\affiliation{Laboratoire de Physique de l'Ecole Normale Sup\'erieure, ENS, Universit\'e PSL, CNRS, Sorbonne Universit\'e, Universit\'e de Paris, F-75005 Paris, France}


\date{\today}

\begin{abstract}
Physical learning networks use fundamental principles to perform efficient computations for inference and training; resistive circuits, for example, implement input-output functions through Kirchhoff’s laws.
Although these platforms solve machine-learning tasks, little is known about their inductive biases: how their solutions differ from those of artificial models and how those differences translate into distinct interpolation (achieving zero training error) and generalization properties as network size increases.
Here we introduce a solvable model---a resistor-based linear perceptron in a teacher-student setting---and characterize the inductive bias of Kirchhoff’s current law.
Charge conservation distinguishes this implementation from standard linear perceptrons by two mechanisms: imposing a finite capacity that constrains the effective weights and inducing a non-Euclidean learning geometry with implicit $\ell_1$ and $\ell_2$ regularizations.
Using zero-temperature replicas, we reveal a learning phase diagram governed by capacity and overparameterization, distinguishing three learning regimes: ordinary least squares, LASSO regression, and Bregman interpolation.
Compared to artificial models, finite capacity promotes sparsity, removes the noise-induced divergence in generalization error, and shifts interpolation to higher levels of overparameterization.
At finite size, the same non-Euclidean geometry also produces exponential or algebraic relaxation towards the learning solutions.
Our results are consistent with recent experimental observations and, for the first time, connect the physical implementation of a learning network to its high-dimensional statistical properties.
\end{abstract}


\maketitle

\section{Introduction}

Overparameterized artificial learning models can interpolate (perfectly fit) their training data while retaining predictive accuracy on unseen inputs~\cite{krogh1992generalization,belkin2019reconciling,hastie2022surprises,bartlett2020benign}.
Such situations are often associated with a signature dubbed double descent~\cite{belkin2019reconciling}, where, as model size increases relative to the number of samples, the prediction error can rise near the onset of interpolation and then decrease again.
This signature, observed across different datasets, models, and architectures, has found tractable theoretical explanations in simple models of linear regression and two-layer neural networks, including the amplification of label noise near the interpolation threshold and the role of the learning rule in selecting the interpolators~\cite{krogh1992generalization,hastie2022surprises,belkin2019reconciling,bartlett2020benign,rocks2022memorizing,advani2020high}.

Physical learning systems introduce an additional source of bias: the laws governing the device.
These platforms exploit simple physical processes for fast and low-energy computation and learning~\cite{stern2023learning,kudithipudi2025neuromorphic,momeni2025training,wright2022deep}.
Resistive devices, for example, encode inputs and outputs in voltages and tune their responses through conductances~\cite{dillavou2024machine,kendall2020training,guzman2026unsupervised,burr2015experimental}.
Their input-output relations obey Kirchhoff's laws, so a tunable conductance does not necessarily act as an independently adjustable regression coefficient.
This simple physical requirement shapes both the dynamics and the space of learned configurations compared to artificial systems~\cite{stern2025physical,guzman2025microscopic,mcginnis2026conservation}.
Kirchhoff's laws are also a crucial ingredient for local learning rules~\cite{scellier2017equilibrium,stern2021supervised}, allowing the experimental implementation of decentralized and autonomous learning without a central processor~\cite{dillavou2024machine}.
These networks provide an experimental setting for studying generalization, with recent measurements revealing double descent and interpolation at higher levels of overparameterization than predicted by standard large-system theory~\cite{dillavou2026double}.

These observations motivate a closer examination of the inductive bias introduced by a network’s physical implementation. 
Understanding this bias becomes particularly important if physical learning and neuromorphic computing are to move beyond tabletop demonstrations and fulfill their promise of energy-efficient computation on large-scale machine learning tasks. 
Yet developing a theoretical description of current experiments is challenging because the networks are nonlinear, recurrent, and affected by imperfections~\cite{dillavou2026double,dillavou2025understanding}.
A tractable theory is therefore needed to determine how the physical laws shape interpolation and generalization as network size increases.

In this article we address this problem with a solvable model: a resistor implementation of a linear perceptron with gradient descent dynamics.
Although its predictions are linear in the inputs, Kirchhoff's current law makes its effective weights nonlinear functions of the tunable parameters, inducing a non-Euclidean learning geometry.
As a result, the network implicitly regularizes solutions without any penalty in the training loss function.
Using replicas, we predict the training loss and generalization error (risk) in the high-dimensional limit and confirm these predictions with finite-size simulations.
Concretely, compared to a standard linear perceptron, we show that Kirchhoff's current law
(i) induces two new regularized learning regimes;
(ii) delays interpolation to higher levels of overparameterization;
(iii) removes the risk divergence at the interpolation threshold;
and (iv) slows convergence to the learning solutions (Fig.~\ref{fig:summary_resistor_perceptron}).
Our work connects physical learning to a broader class of learning phenomena using a simple yet generic system serving as the basis of more complex learning networks~\cite{guzman2026unsupervised,kendall2020training}.

The article is organized as follows:
Section~\ref{sec:framework} defines the learning problem in a teacher-student framework.
Section~\ref{sec:resistor} derives the circuit parameterization, its input-output relation, and its learning dynamics.
Section~\ref{sec:fixedpoints} classifies the learning fixed points, making formal connections to regularized optimization problems.
Section~\ref{sec:thermo} determines the high-dimensional statistics via the replica method and defines the learning phase diagram.
We then connect these regimes to their relaxation dynamics in Sec.~\ref{sec:convergence}.
Finally, Sec.~\ref{sec:discussion} discusses the implications of our work, experimental comparisons, and extensions.

\section{Learning framework\label{sec:framework}}
We consider a teacher-student supervised learning framework. The training data consist of a design matrix of $N$ inputs and $P$ independent training samples, $X\in \mathbb R^{P\times N}$, and outputs $y\in\mathbb R^P$. The data are generated by a teacher $ w^\star\in\mathbb R^N$ according to
\begin{equation}
    y=Xw^\star + \xi,
\end{equation}
where each entry is independent and normally distributed, $X_{\mu i}\sim \mathcal N(0,1/N)$ and $\xi_\mu\sim\mathcal N(0,\sigma^2)$.
This normalization gives an order-one output when $\Vert w^\star\Vert_2^2/N$ is of order one.
We denote the ratio of the number of inputs to the number of samples as $\alpha=N/P$, with $\alpha<1$ and $\alpha>1$ indicating the underparameterized and overparameterized regimes, respectively.

The student is a linear input-output model implemented by the resistor network described below.
It predicts $X w(g)$, where the effective regression coefficients depend on the tunable parameters $ g\in \mathbb R^N$.
The learning problem is for $ w( g)$ to estimate the teacher $ w^\star$ based on the training data $\mathcal D=(X, y)$.

\section{Resistor-based linear perceptron\label{sec:resistor}}

\subsection{Circuit parameterization and inference}
\begin{figure*}
\begin{center}
\includegraphics[width=\textwidth]{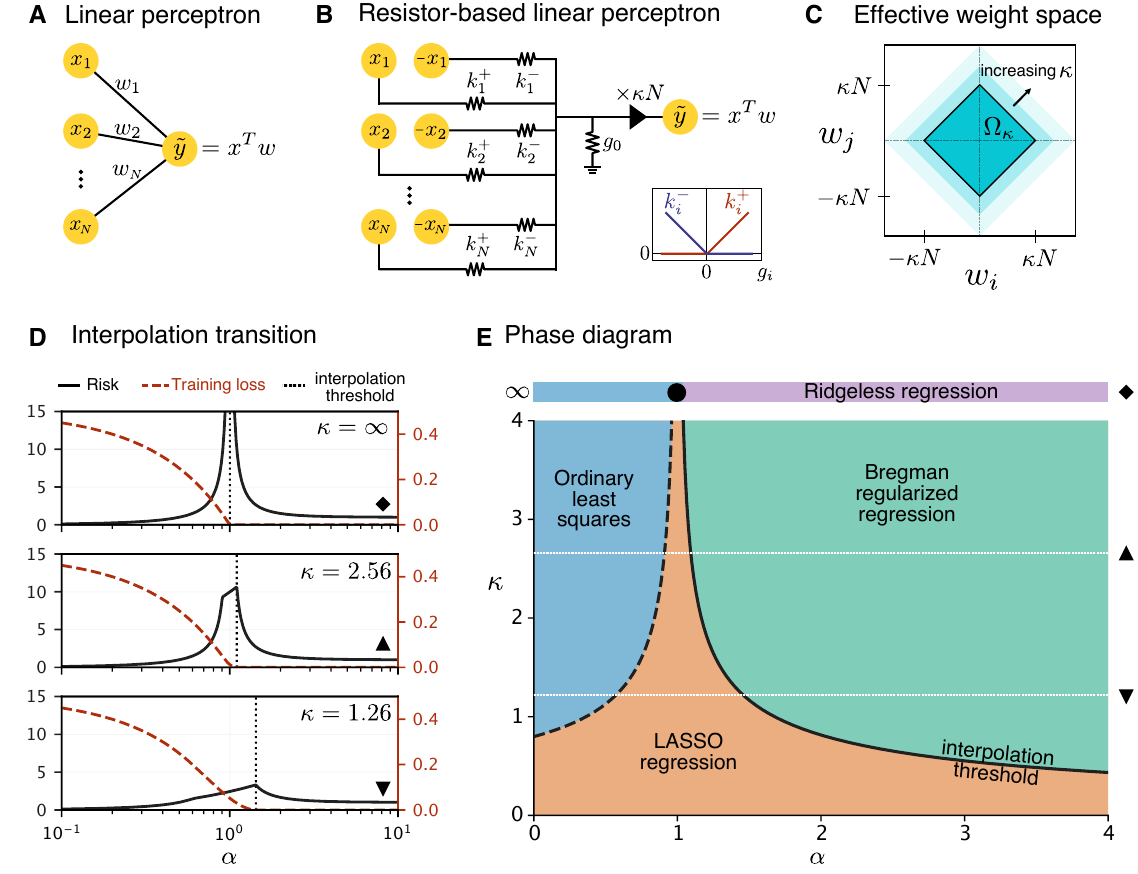} 
\caption{{\bf Resistor perceptron and its learning regimes.} 
{\bf A.} A linear perceptron maps the input $x=(x_1,x_2,\ldots,x_N)$ to $\tilde y = x^Tw$, with $w\in \mathbb R^N$.
{\bf B.} The resistor implementation uses paired inputs $\pm x_i$, tunable conductances $k_i^\pm=(\pm g_i)_+$, and a fixed ground conductance $g_0$. Amplifying the equilibrated output voltage by $\kappa N$ gives the effective weights of Eq.~\eqref{eq:mapwg}. The inset shows the conductance parameterization in terms of the gate voltage.
{\bf C.} Kirchhoff's current law bounds the effective weights to lie in the $\ell_1$ ball of radius $\kappa N$, $\Omega_\kappa$.  Increasing $\kappa$ expands this domain and recovers the standard linear perceptron case in the $\kappa\rightarrow\infty$ limit.
{\bf D.} Thermodynamic risk $\mathcal R$ (black, left axes) and training loss $L_{\mathcal D}$ (red dashed, right axes) for $\kappa=\infty,2.56,1.26$, from top to bottom, with $r=\sigma=1$. Vertical dotted lines mark the interpolation thresholds, where the training loss vanishes. Finite capacity $\kappa$ shifts the interpolation to $\alpha>1$ and removes the risk divergence of unconstrained regression.
{\bf E.} Thermodynamic phase diagram for $r=\sigma=1$ as a function of the capacity $\kappa$ and the overparameterization ratio $\alpha$. Kirchhoff's constraint manifests as an implicit bias, effectively selecting distinct types of regularizers.
The dashed boundary separates ordinary least squares (OLS) from LASSO regression, and the solid boundary marks the onset of Bregman interpolation.
The two lines converge at $\alpha = 1$ as $\kappa\to\infty$, shown in the upper strip, recovering the case of the linear perceptron and its unconstrained ridgeless limit with interpolation at $\alpha =1$.
Matching symbols in D and E locate the parameters in the phase diagram.
}
\label{fig:summary_resistor_perceptron}
\end{center}
\end{figure*}

A linear perceptron maps an input $x$ to $\tilde y =x^T w$, see Fig.~\ref{fig:summary_resistor_perceptron}A.
We implement this relation using the resistor network in Fig.~\ref{fig:summary_resistor_perceptron}B.
There, a single output node is connected to paired input nodes held at $+x_i$ and $-x_i$, with conductances $k_i^+\geq 0$ and $k_i^-\geq 0$, respectively.
Doubling inputs allows for signed effective weights even though conductances are nonnegative.
Following Ref.~\cite{guzman2026unsupervised}, we parameterize each pair of conductances by a gate voltage $g_i\in\mathbb R$,
\begin{equation}
    k_i^+=(g_i)_+,\qquad k_i^-=(-g_i)_+,
\end{equation}
where $(a)_+=\max(0,a)$.
In other words, the sign of the gate voltage sets one conductance to $|g_i|$ while the other to zero, see inset of Fig.~\ref{fig:summary_resistor_perceptron}B.
The output is shunted to ground by a fixed conductance $g_0>0$ and amplified by a constant gain $\kappa N$.

For a given sample $\bm x=(x_1,x_2,...,x_N)$ and amplified output voltage $\tilde y$, Kirchhoff's current law imposes the following relation at steady state
\begin{align}
    \tilde y &=\sum_{i=1}^Nx_i\left(\kappa N\frac{g_i}{g_0+\sum_{j=1}^N|g_j|}\right).
\end{align}
Therefore, for a design matrix $X$, the resistor network outputs $X w( g)$, with effective weights given by
\begin{equation}
    w( g)=\kappa N\frac{g}{g_0+\Vert  g\Vert_1},
    \label{eq:mapwg}
\end{equation}
where $\Vert g\Vert_1=\sum_i^N|g_i|$  is the $\ell_1$ norm of the vector $g$.
The linear gain, proportional to $N$, compensates the growth of the total input conductance.
In particular, gates with order-one components give effective weights of order one, consistent with the input normalization.
The dimensionless parameter $\kappa$, which we call capacity, controls the weight scale independently of $N$.

The map~\eqref{eq:mapwg} is nonlinear even though the prediction is linear in $x$.
While gate voltages can take any real value, effective weights lie in the $\ell_1$ ball $\Omega_\kappa=\{w, \Vert w\Vert_1\leq \kappa N\}$, illustrated in Fig.~\ref{fig:summary_resistor_perceptron}C.
For fixed $N$, only when $\kappa\to\infty$ can the effective weights span all real space, as in an artificial linear perceptron.
Inside $\Omega_\kappa$, the inverse map is
\begin{equation}
    g(w)=\frac{g_0 w}{\kappa N-\Vert w\Vert_1},
\end{equation}
and approaching the boundary requires diverging gate voltages.
The restriction on realizable weights and the singular boundary will determine both learning regimes and their convergence properties.

\subsection{Learning dynamics: gradient and mirror descent}
We train the gate voltages by minimizing the squared loss over the training data, 
\begin{equation}
    L_\mathcal D(w)=\frac{1}{2P}\Vert Xw-y\Vert_2^2,
    \label{eq:loss}
\end{equation}
using gradient descent.
For all theoretical purposes we work in the flow limit, in which the learning dynamics become
\begin{equation}
    \frac{dg}{dt} = -\eta\nabla_gL_\mathcal D(w(g)),
    \label{eq:gradientflowg}
\end{equation}
where $\eta$ is the learning rate.
Inspired by experiments~\cite{dillavou2024machine}, we assume that electrical relaxation is much faster than learning, so that the output voltage equilibrates before gate voltages change.

Notice that any gradient-based rule, such as~\eqref{eq:gradientflowg}, is incomplete for the resistor network, as the absolute values in Eq.~\eqref{eq:mapwg} can make the map nondifferentiable when some gate voltages vanish.
While such situations may be experimentally rare, to make analytical progress we must complement the rule and provide a definition at the nondifferentiable points.
In the following we present one extension called mirror gradient descent~\cite{beck2003mirror}.

For nonzero gate voltages (or effective weights), the Jacobian $J_{ij}=\partial w_i/\partial g_j$ transforms Eq.~\eqref{eq:gradientflowg} into
\begin{equation}
    \frac{dw}{dt} = -\eta JJ^T\nabla_wL_\mathcal D.
    \label{eq:gradientfloww}
\end{equation}
Geometrically, this corresponds to gradient descent in curved space with metric $\left[JJ^T\right]^{-1}$.
As derived in Appendix~\ref{sec:appendixResistor}, this metric is proportional to the Hessian of a strictly convex potential,
\begin{equation}
 [JJ^T]^{-1}=\frac{\nabla_w^2\Psi}{\kappa N-\Vert w\Vert_1},
\end{equation}
with
\begin{equation}
    \Psi(w)=\frac{g_0^2\|w\|_2^2}{2(\kappa N-\|w\|_1)},
    \qquad \|w\|_1< \kappa N.
    \label{eq:mainmirrorpotential}
\end{equation}
Introducing the rescaled time coordinate $s$ through $ds/dt=\eta(\kappa N-\Vert w\Vert_1)$, shrinking time as $w$ gets closer to the boundary of $\Omega_\kappa$, Eq.~\eqref{eq:gradientfloww} becomes
\begin{equation}
    \frac{dw}{ds} = -\left[\nabla_w^2\Psi\right]^{-1}\nabla_wL_\mathcal D,
    \label{eq:MDweightsmirrortime}
\end{equation}
or equivalently,
\begin{equation}
\frac{d}{ds}(\nabla_w\Psi)=-\nabla_wL_\mathcal D,
\label{eq:mirrorgradientw}
\end{equation}
corresponding to a Hessian Riemannian gradient flow with metric $\nabla^2\Psi$~\cite{alvarez2004hessian}.

The previous results assumed nonzero effective weights (or gate voltages). To extend the dynamics to the nondifferentiable points, we introduce a continuous dual variable $\theta$,
\begin{equation}
\frac{d\theta}{ds}=-\nabla_wL_{\mathcal D},
\qquad \theta\in\partial\Psi(w),
\label{eq:mirrorgradientflow}
\end{equation}
with $w=\nabla_\theta \Psi^\star(\theta)$ and $\Psi^\star$ the convex conjugate. 
The notation $\theta\in\partial\Psi(w)$ indicates that $\theta$ is a ``subgradient'' of $\Psi(w)$, reducing to $\theta = \nabla_w\Psi(w)$ wherever $\Psi$ is differentiable.
However, at any zero weight $w_i=0$, the dual variable can still evolve yet satisfy $w_i=\partial\Psi^\star(\theta)/\partial \theta_i = 0$.
This type of dynamics is known as mirror descent~\cite{beck2003mirror,li2022implicit}, where the original variable $w$ is updated through the evolution of the dual variable $\theta$.
Appendix~\ref{sec:appendixResistor} describes the inverse mirror map and Appendix~\ref{sec:AppendixNumerics} its numerical implementation.

While not used in the analytical results, we briefly discuss another simple extension of the gradient descent dynamics. Ultimately, the problematic part is taking the derivative of the absolute value at zero. One could simply consider $\partial|g_i|/\partial g_i= 0$ for $g_i=0$, at the expense of having discontinuous gradients $\theta$.
In Appendix~\ref{sec:AppendixComparisonnumerics} we numerically show that both methods, mirror descent and gradient descent with discontinuities, converge to the same type of solutions, and that both are captured by our theoretical analysis.
In the next two sections we study the properties of the fixed points of the mirror descent dynamics, first for single realizations and then at the statistical, high-dimensional level.

\section{Fixed points\label{sec:fixedpoints}}
\begin{figure}
\begin{center}
\includegraphics[width=\columnwidth]{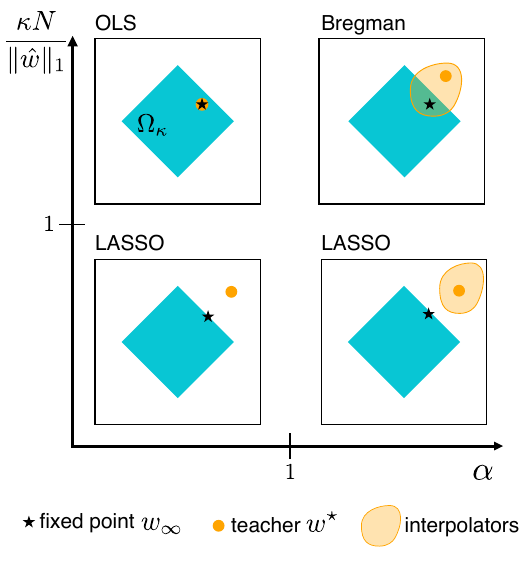} 
\caption{{\bf Schematic representation of the learning fixed points at zero noise.}
The fixed-point classification is based on two parameters: $\alpha$, distinguishing whether there is a single global minimum (left) or at least one interpolator (right), and $\kappa N/\Vert\hat w\Vert_1$, indicating whether the unconstrained minimizer $\hat w=\hat w_{\text{OLS}}$ (left) or the minimum $\ell_1$ norm interpolator $\hat w=\hat w_{\text{BP}}$ (right) is inside $\Omega_{\kappa}$.
For pedagogical reasons, we illustrate the case of zero noise $\sigma =0$ where the OLS fixed point and teacher coincide and depict the affine interpolator set with an irregular shape.
}
\label{fig:drawingclassification}
\end{center}
\end{figure}

The type of fixed point $w_\infty$ found by the learning dynamics can be classified by two geometric arguments depending on the values of $\alpha$ and $\kappa$.
First, whether the training loss admits a unique unconstrained minimizer or an affine family of interpolators.
Second, whether the unconstrained minimizer lies strictly inside $\Omega_\kappa$. 
As we show next, these two criteria, illustrated in Fig.~\ref{fig:drawingclassification}, endow the fixed points with distinctive regularization properties, summarized in Table~\ref{tab:tab1}.

\subsection{Underparameterized case $(\alpha\leq1)$}

For $\alpha \leq 1$, $X$ has full column rank and therefore $L_\mathcal D$ is a strictly convex function.
Its unique unconstrained minimizer, solving an ordinary least squares (OLS) regression, is
\begin{equation}
    \hat w_{\text{OLS}}=(X^TX)^{-1}X^Ty.
    \label{eq:OLSestimator}
\end{equation}
If $\Vert \hat w_{\text{OLS}} \Vert_1< \kappa N$, the fixed point is $w_\infty = \hat w_{\text{OLS}}$, since the loss function is a Lyapunov function of Eq.~\eqref{eq:mirrorgradientflow}.
If $\Vert\hat w_{\text{OLS}}\Vert_1>\kappa N$, the capacity constraint is active, so the fixed point cannot reach the unconstrained minimizer and instead solves a LASSO regression~\cite{tibshirani1996regression}:
\begin{align}
    w_\infty
    &=\underset{\|w\|_1\leq \kappa N}{\arg\min}\;L_{\mathcal D}(w)\nonumber\\
    &=\arg\min_w\left\{L_{\mathcal D}(w)+\frac{\lambda}{N}\|w\|_1\right\},
    \label{eq:lasso}
\end{align}
where $\lambda$ is chosen so that 
\begin{equation}
\Vert w_\infty\Vert_1 =\kappa N.
\label{eq:selfconsistentLASSO}
\end{equation}
The denominator $N$ is added for later convenience to keep the objective intensive.

\subsection{Overparameterized case $(\alpha>1)$}

For $\alpha >1$, $\text{rank}(X)=P<N$, leading to a nontrivial null space.
The unconstrained minimizers have zero loss, known as interpolators, and form the affine set $Xw=y$.
Adding a vector in $\ker X$ to any interpolator gives a new interpolator.
The minimum $\ell_1$-norm interpolator, obtained by basis pursuit~\cite{chen2001atomic}, determines whether the affine set intersects $\Omega_\kappa$,
\begin{equation}
    \hat w_{\mathrm{BP}}=\underset{Xw=y}{\arg\min}\;\|w\|_1.
\end{equation}
If $\Vert \hat w_{\text{BP}}\Vert_1>\kappa N$, no feasible interpolator exists.
Then, from the Gaussianity of $X$ and the convexity of $\Omega_\kappa$ and $L_\mathcal D$, the unique fixed point has positive loss with $\Vert w_\infty\Vert_1=\kappa N$ and solves the LASSO regression of Eq.~\eqref{eq:lasso}~\cite{tibshirani2013lasso}.
If $\Vert\hat w_{\text{BP}}\Vert_1\leq \kappa N$, feasible interpolators exist, and the mirror descent dynamics select one according to the initial state.
We next show that in this last regime, the selected fixed point relates to an elastic-net problem~\cite{zou2005regularization}.

\subsection*{Bregman selection among interpolators}
For an initial state $\theta_0\in \partial\Psi(w_0)$, we introduce the Bregman divergence 
\begin{equation}
    D_\Psi(w,w_0)\equiv\Psi(w)-\Psi(w_0)-\theta_0^T(w-w_0).
\end{equation}
We will show that the unique interpolator chosen by the mirror dynamics is the unique minimizer of the Bregman divergence.

Direct integration of Eq.~\eqref{eq:mirrorgradientflow} gives
\begin{equation}
    \theta(s)-\theta_0=-\frac{1}{P} X^T\int_0^s(Xw(s')-y)ds'.
    \label{eq:integratedtheta}
\end{equation}
Therefore, $\theta(s)-\theta_0$ remains in the image of $X^T$ and we can write $\theta_\infty-\theta_0 = -X^T\nu$ for some vector $\nu$.
Convexity of $\Psi$ implies, for any other interpolator $\bar w\neq w_\infty$, 
\begin{equation}
    \Psi(\bar w)-\Psi(w_\infty)\geq \theta_\infty ^T(\bar w-w_\infty)
\end{equation}
and thus
\begin{align}
\!\!\!D_\Psi(\bar w,w_0)\!-\!D_\Psi(w_\infty,w_0) \!&= \!\Psi(\bar w)-\Psi(w_\infty)-\theta_0^T(\bar w-w_\infty)\nonumber\\
&\geq (\theta_\infty-\theta_0)^T(\bar w-w_\infty)\nonumber\\
&=-\nu^TX(\bar w-w_\infty)=0.
\end{align}
The fixed point is therefore the unique interpolator minimizing the Bregman divergence,
\begin{equation}
    w_\infty = \arg\min_{Xw=y}D_\Psi(w,w_0),
\end{equation}
which explicitly depends on the initial condition. 
In the rest of the paper, for simplicity, we focus on the zero initial condition $\theta_0=w_{0}=0$, giving
\begin{equation}
    w_\infty = \arg\min_{Xw=y}\Psi(w).
\end{equation}

This minimization has an equivalent elastic-net form~\cite{zou2005regularization} that mixes $\ell_1$ and $\ell_2$ penalties.
For a nonzero interior fixed point, let 
\begin{equation}
    \Lambda(w_\infty)
    \equiv\frac{g_0^2}{\Psi(w_\infty)}
    =\frac{2(\kappa N-\|w_\infty\|_1)}{\|w_\infty\|_2^2}\geq0.
\end{equation}
By definition, for any feasible interpolator $\bar w$, the inequality $\Psi(\bar w)\geq\Psi(w_\infty)$ is equivalent to
\begin{equation}
    \|\bar w\|_1+\frac{\Lambda(w_\infty)}{2}\|\bar w\|_2^2 \geq \|w_\infty\|_1+\frac{\Lambda(w_\infty)}{2}\|w_\infty\|_2^2=\kappa N.
\end{equation}
In other words, among all the interpolators, $w_\infty$ is the one minimizing the self-consistent elastic-net objective
\begin{equation}
    w_\infty=\arg\min_{Xw=y}
    \left\{\|w\|_1+\frac{\Lambda(w_\infty)}{2}\|w\|_2^2\right\},
    \label{eq:bregmanmin}
\end{equation}
where the relative strength of the two penalties is determined by the fixed point itself.
To recast this problem with separable penalties, we introduce the auxiliary estimator
\begin{equation}
    w_{\Lambda,\delta} = \arg\min_w\left\{L_\mathcal D(w)+\frac{\delta}{N}\left(\Vert w\Vert_1+\frac{\Lambda}{2}\Vert w\Vert_2^2\right)\right\}.
    \label{eq:elasticnet}
\end{equation}
For fixed $\Lambda\geq0$, the limit $\delta\to 0$ selects the elastic-net interpolator, and the desired fixed point is obtained by imposing
\begin{equation}
    \|w_\infty\|_1+\frac{\Lambda}{2}\|w_\infty\|_2^2=\kappa N.
    \label{eq:selfconsistentBregman}
\end{equation}
\\

We have shown that Kirchhoff's law regularizes the learning solutions through $\ell_1$ and $\ell_2$ penalties, as summarized in Table~\ref{tab:tab1}.
Next, we characterize their learning performance and geometry as the system size goes to infinity.

\begin{table*}
\centering
\renewcommand{\arraystretch}{2.0}
\setlength{\tabcolsep}{4pt}
\begin{tabular}{|c|c|>{\centering\arraybackslash}p{0.49\textwidth}|c|}
\hline
Regime & Feasibility criterion & Fixed-point minimization & Class\\
\hline
$P\geq N$ & $\|\hat w_{\mathrm{OLS}}\|_1\leq\kappa N$
& \raisebox{0pt}[\dimexpr\height+8pt\relax][\dimexpr\depth+8pt\relax]{%
  $\displaystyle \operatorname*{arg\,min}_{w} L_{\mathcal D}(w)$} & OLS\\
\hline
$P\geq N$ & $\|\hat w_{\mathrm{OLS}}\|_1>\kappa N$
& \multirow{2}{=}{\centering $\displaystyle \begin{gathered}
\operatorname*{arg\,min}_{w}\left\{L_{\mathcal D}(w)+\frac{\lambda}{N}\|w\|_1\right\},\\
\lambda\geq0,\qquad \|w_\infty\|_1=\kappa N
\end{gathered}$} & \multirow{2}{*}{LASSO}\\
\cline{1-2}
$P<N$ & $\|\hat w_{\mathrm{BP}}\|_1>\kappa N$
& & \\
\hline
$P<N$ & $\|\hat w_{\mathrm{BP}}\|_1\leq\kappa N$
& \raisebox{0pt}[\dimexpr\height+6pt\relax][\dimexpr\depth+6pt\relax]{$\displaystyle \begin{gathered}
\lim_{\delta\to0^+}\operatorname*{arg\,min}_{w}\left\{L_{\mathcal D}(w)
+\frac{\delta}{N}\left(\|w\|_1+\frac{\Lambda}{2}\|w\|_2^2\right)\right\},\\[3pt]
\Lambda\geq0,\qquad
\|w_\infty\|_1+\frac{\Lambda}{2}\|w_\infty\|_2^2=\kappa N
\end{gathered}$} & Bregman\\
\hline
\end{tabular}
\caption{\label{tab:tab1}
{\bf Fixed points of mirror descent.}}
\end{table*}

\section{Learning performance in the high-dimensional limit\label{sec:thermo}}

The classification above determines the learning solution for a given dataset. 
We now study its typical behavior in the high-dimensional limit, $P,N\rightarrow \infty$ at fixed $\alpha=N/P$, for independent Gaussian teacher weights, $w_i^\star\sim\mathcal N(0,r^2)$.
While quantities such as the training loss and the generalization error are highly nonlinear functions of the random design matrix $X$, in the thermodynamic limit they self-average and are described by deterministic observables.
We obtain these limiting predictions using replicas at zero temperature~\cite{watkin1993statistical,seung1992statistical}, whose derivation is given in detail in Appendix~\ref{sec:appendixReplica}.
Here we restrict ourselves to presenting the main results: a set of self-consistent equations that identify the learning regimes and determine their performance.
We first introduce the observables and the critical capacity, and then discuss the theoretical predictions together with numerical results for finite systems.
For comparison, throughout this section we also present results for ridgeless regression~\cite{krogh1992generalization,hastie2022surprises}, i.e., the limit $\kappa\to\infty$, corresponding to the fixed points of a standard linear perceptron under gradient descent dynamics and zero initialization.

\subsection{Thermodynamic observables}
The training loss $L_\mathcal D$ of Eq.~\eqref{eq:loss} quantifies the learning performance on the training data.
For an independent unseen input $x_0$ drawn from the same distribution as the rows of $X$, the prediction risk (generalization error) is
\begin{align}
    \mathcal R_\mathcal D &= \mathbb E_{x_0}[(x_0^T(w_{\infty}-w^\star))^2|\mathcal D,\theta_0=0]\\
    &=\frac{1}{N}\Vert w_\infty-w^\star\Vert^2_2,
\end{align}
which measures the error relative to the noiseless teacher output.
For a noisy output, the mean squared error is simply $\mathcal R_\mathcal D+\sigma^2$.
The risk naturally admits a decomposition in terms of geometric overlaps
\begin{equation}
    \mathcal R_{\mathcal D}=q_{\mathcal D}-2M_{\mathcal D}+r_{\mathcal D}^2,
    \label{eq:risk}
\end{equation}
where
\begin{equation}
 q_{\mathcal D}=\frac{\|w_\infty\|_2^2}{N},
 \quad
 M_{\mathcal D}=\frac{w_\infty^Tw^\star}{N},
 \quad
 r_{\mathcal D}^2=\frac{\|w^\star\|_2^2}{N}.
\end{equation}
The self-overlap $q_{\mathcal D}$ measures the mean squared magnitude of the learned weights, whereas $M_{\mathcal D}$ measures their overlap with the teacher.
Additionally, we introduce the mean absolute weight 
\begin{equation}
    m_\mathcal D = \frac{\Vert w_\infty\Vert_1}{N}.
\end{equation}
In the thermodynamic limit, we denote quantities without the dataset subscript, so that $L_{\mathcal D}\to L$, $r_{\mathcal D}^2\to r^2$, and $\mathcal R=q-2M+r^2$.

For each learning regime, the fixed points can be represented by the general regularized estimator
\begin{equation}
 w_\lambda=\arg\min_w\left\{
 L_{\mathcal D}(w)+\frac{\lambda}{N}\sum_{i=1}^NV(w_i)
 \right\}.
 \label{eq:generalminimization}
\end{equation}
OLS corresponds to $\lambda=0$ for $\alpha<1$. For LASSO, $V(w)=|w|$ and $\lambda$ is chosen to enforce $m_\mathcal D =\kappa$.
For Bregman interpolation, $V(w)=|w|+\Lambda w^2/2$ and the limit $\lambda\to0$ selects the interpolator, with $\Lambda$ determined by Eq.~\eqref{eq:selfconsistentBregman}.

For a Gaussian teacher, the replica equations reduce this problem to a Gaussian variable $U\sim\mathcal N(0,\Sigma^2)$ and a set of self-consistent equations
\begin{align}
    q&=\mathbb E_{U}\left[\text{prox}_{\gamma V}(U)^2\right],\label{eq:qthermo}\\
    M&=r^2\mathbb E_U\left[\text{prox}_{\gamma V}'(U)\right],\\
    \Sigma^2&=r^2+\alpha(q-2M+r^2+\sigma^2),\\
    \gamma&=\frac{\lambda}{1-\alpha M/r^2}\label{eq:gammathermo},\\
    m&=\mathbb E_U[|\operatorname{prox}_{\gamma V}(U)|],\\
    L&=\frac12\left(1-\frac{\alpha M}{r^2}\right)^2(\sigma^2+\mathcal R),
    \label{eq:Lthermo}
\end{align}
where 
\begin{equation}
    \text{prox}_{\gamma V}(x)=\arg\min_w\left[\gamma V(w)+\frac{1}{2}(w-x)^2\right]
\end{equation}
is known as the proximal map, with analytical expressions given in Appendix~\ref{sec:appendixMinimizerEquations}.
For the LASSO and Bregman regimes, these equations are closed by the capacity conditions of Eqs.~\eqref{eq:selfconsistentLASSO} and~\eqref{eq:selfconsistentBregman}, respectively.

\subsection{Critical capacity and learning regimes}
\begin{figure}
\begin{center}
\includegraphics[width=\columnwidth]{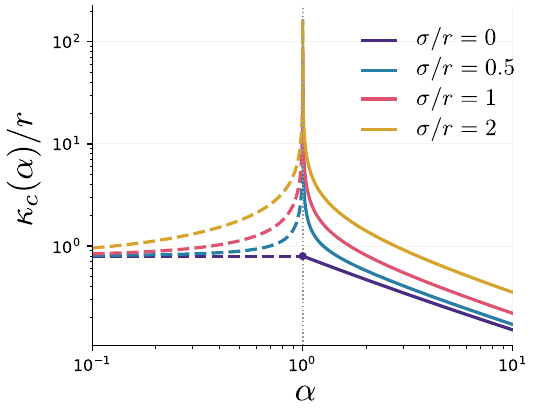} 
\caption{{\bf Critical capacity in the thermodynamic limit.}
Analytical normalized critical capacity $\kappa_c(\alpha)/r$ for Gaussian teachers with different noise-to-signal ratios $\sigma/r$.
Dashed branches give $m_{\mathrm{OLS}}/r$ for $\alpha<1$, and solid branches give $m_{\mathrm{BP}}/r$ for $\alpha>1$. 
In the thermodynamic limit, $\kappa<\kappa_c$ selects LASSO, whereas for $\kappa>\kappa_c$ the solution is OLS for $\alpha<1$ and a Bregman-selected interpolator for $\alpha>1$.
For nonzero noise, $\kappa_c$ diverges as $\alpha\to1$. The noiseless curve remains finite, with $\kappa_c(1)/r=\sqrt{2/\pi}$ marked by a dot.}
\label{fig:criticalCapacity}
\end{center}
\end{figure}

The previous results define a set of self-consistent relations for every regime, yet they do not select the regime for a given choice of hyperparameters $\alpha$ and $\kappa$.
To do so, we extend the criterion introduced in Sec.~\ref{sec:fixedpoints} to a critical capacity in the thermodynamic limit,
\begin{equation}
    \kappa_c(\alpha)=
    \begin{cases}
    m_{\mathrm{OLS}}(\alpha),&\alpha<1,\\
    m_{\mathrm{BP}}(\alpha),&\alpha>1,
    \end{cases}
\end{equation}
where $m_{\mathrm{OLS}}$ and $m_{\mathrm{BP}}$ denote the limiting mean absolute weights of the unconstrained OLS estimator and the basis-pursuit interpolator, respectively.
Below this capacity ($\kappa<\kappa_c$), the fixed points solve the LASSO regression.
Above it ($\kappa>\kappa_c$), the solution is OLS for $\alpha<1$ and a Bregman-selected interior interpolator for $\alpha>1$.
On the overparameterized side, $\kappa=m_{\text{BP}}(\alpha)$ is the basis-pursuit boundary, where interpolation first becomes feasible for the resistor network.
Figure~\ref{fig:criticalCapacity} shows the two branches for different noise-to-signal ratios.

On the underparameterized side, the critical capacity is given by
\begin{equation}
    m_{\text{OLS}}(\alpha)=\sqrt{\frac{2}{\pi}}\sqrt{r^2+\frac{\sigma^2\alpha}{1-\alpha}}.
    \label{eq:maincriticalOLS}
\end{equation}
For nonzero noise, this quantity diverges as $\alpha\to1^-$.
Thus, when an OLS region exists, a finite-capacity circuit leaves it before reaching the singularity.
In other words, fitting noisy data along increasingly weakly constrained directions requires weights outside the feasible $\Omega_\kappa$ domain.
Notice that if $\kappa< r\sqrt{2/\pi}$, even the teacher's typical $\ell_1$ norm exceeds the capacity and the circuit solves a LASSO regression for any $\alpha<1$.

On the overparameterized side, $m_{\text{BP}}$ is the smallest mean absolute weight compatible with fitting all training data.
Its intersection with a fixed $\kappa$ determines the onset of interpolation.
For nonzero noise, this branch also diverges as $\alpha\to1^+$, so every finite capacity shifts the onset to $\alpha>1$.
Reducing $\kappa$ moves this intersection to larger $\alpha$, extending the LASSO region. The noiseless case differs because $\kappa_c$ remains finite at $\alpha=1$ and a feasible teacher already yields zero loss for $\alpha<1$.
These two branches give the boundaries of the phase diagram in Fig.~\ref{fig:summary_resistor_perceptron}E.

\subsection{Loss, risk, and overlaps}
\begin{figure*}
\begin{center}
\includegraphics[width=0.9\textwidth]{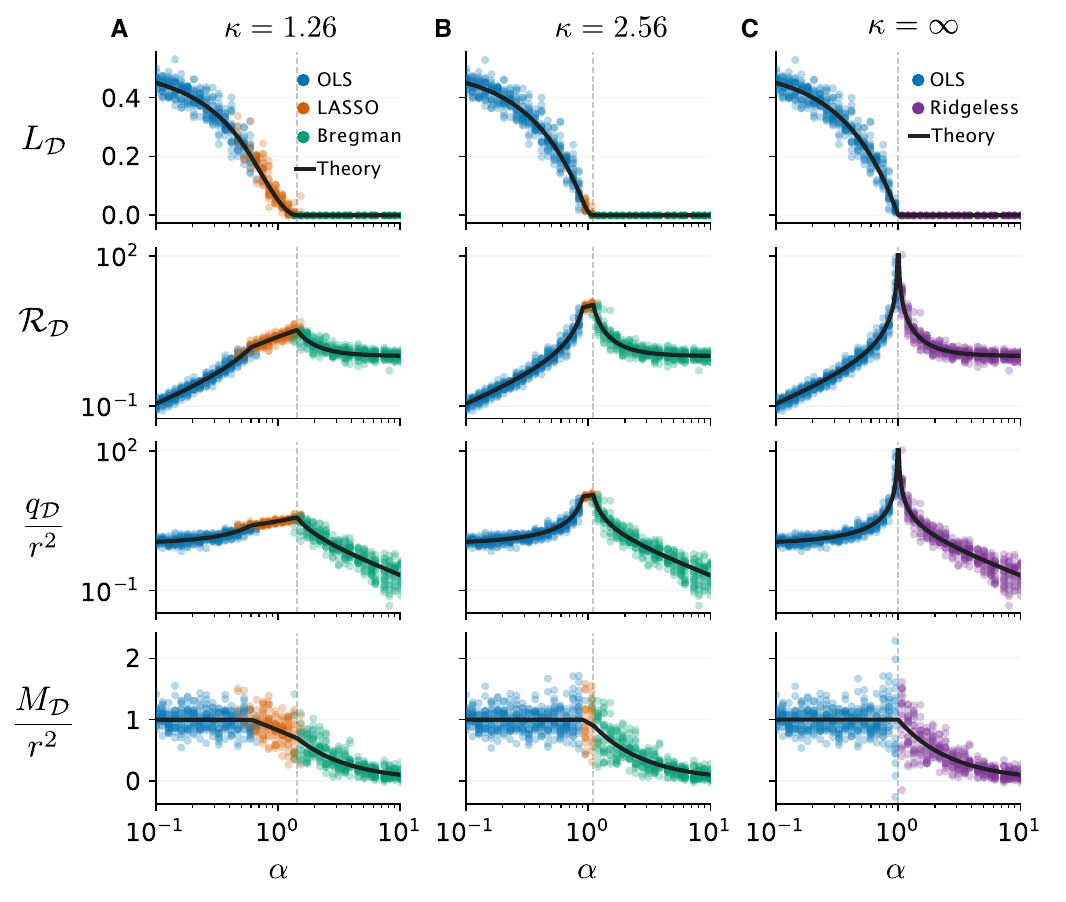} 
\caption{{\bf Macroscopic observables in finite and infinite systems.}
From top to bottom: loss $L_{\mathcal D}$, risk $\mathcal R$, and the dimensionless self-overlap $q_\mathcal D/r^2$ and teacher overlap $M_\mathcal D/r^2$, as functions of $\alpha$.
Columns A to C show $\kappa=1.26,2.56,\infty$, respectively.
Circles show 20 realizations per $\alpha$ value colored by the realized regime, and the black curves show the mean-field prediction.
For $\kappa=\infty$, the overparameterized estimator is the minimum $\ell_2$-norm interpolator.
The vertical dashed lines mark the interpolation threshold, approaching $\alpha=1$ as $\kappa$ increases.
}
\label{fig:thermodynamicObservables-numerics}
\end{center}
\end{figure*}

Figure~\ref{fig:thermodynamicObservables-numerics} compares the thermodynamic predictions (also shown in Fig.~\ref{fig:summary_resistor_perceptron}D) with finite-size realizations for $\kappa=1.26,2.56,\infty$, revealing quantitatively similar results.
The finite-size results are obtained by solving the constrained fixed-point minimizations of Table~\ref{tab:tab1}, as detailed in Appendix~\ref{sec:AppendixNumerics}.
Solving these optimization problems instead of running the learning dynamics ensures that we work in the steady state, but both approaches reveal quantitatively similar outcomes (Appendix~\ref{sec:AppendixComparisonnumerics}).
Here, the reported results consist of ensembles of 20 realizations per $(\alpha,\kappa)$ pair, with $r=1$, $\sigma=1$, and $N=80$ fixed. 

Overall, the loss decreases with $\alpha$ and vanishes at the interpolation threshold, with finite capacity delaying this threshold relative to ridgeless regression.
The risk increases near the onset of interpolation and then decreases, with a finite peak for the two finite capacities.
Ridgeless regression instead has a singularity at $\alpha=1$.
This large prediction error is explained by the self-overlap $q$.
In the OLS regime,
\begin{equation}
 M=r^2,\qquad
 q=r^2+\frac{\sigma^2\alpha}{1-\alpha},\qquad
 \mathcal R=\frac{\sigma^2\alpha}{1-\alpha},
\end{equation}
so label noise is amplified as $\alpha\to1^-$, yielding an increase in $q$ without a compensating increase in the teacher overlap $M$.
At finite capacity, however, the solution leaves the OLS regime before its divergence, and the mean-field approximation predicts a finite risk through the interpolation transition.
For $\sigma>0$, Eq.~\eqref{eq:Lthermo} implies $M=r^2/\alpha$ on the interpolating side.
The self-overlap, on the other hand, is determined by the implicit bias of the resistors and drives the risk past interpolation.
In the Bregman regime, the mirror potential determines the balance between weight magnitude and proximity to the capacity boundary, even though all training samples are fitted.

Because of variability across datasets, realizations at the same $\alpha$ can end up in different regimes, especially near the $\alpha$ values corresponding to critical capacities.
Appendix~\ref{sec:AppendixFiniteSize} shows that these fluctuations decrease as the system size grows.

\subsection{Weight geometry and sparsity}
\begin{figure*}
\begin{center}
\includegraphics[width=0.9\textwidth]{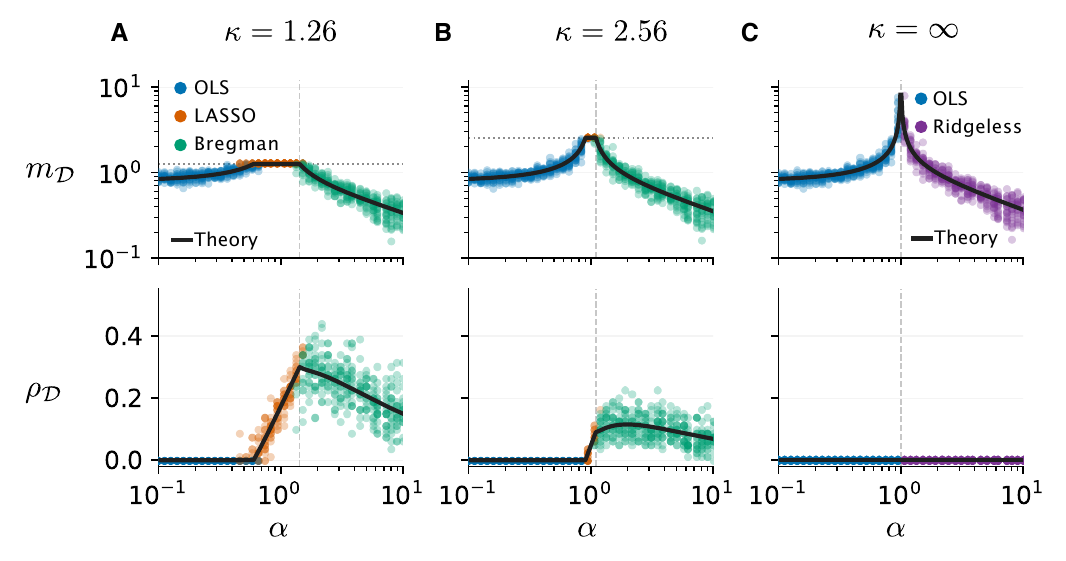} 
\caption{{\bf Mean absolute values and sparsity of the learned weights.} 
$m_{\mathcal D}$ (top) and $\rho_{\mathcal D}$ (bottom) for the same realizations as in Fig.~\ref{fig:thermodynamicObservables-numerics}, with $\kappa=1.26,2.56,\infty$ corresponding to columns A, B, and C, respectively.
For each finite capacity (A and B), the horizontal dotted line identifies $m_\mathcal D = \kappa$.
The vertical dashed line is the interpolation threshold.
For numerical purposes, the zero-weight fraction counts all weights whose magnitudes are smaller than a fixed threshold set to $10^{-6}$.
}
\label{fig:geometry-sparsity}
\end{center}
\end{figure*}

We now examine how these changes in performance are reflected in the learned configurations.
In addition to the mean absolute weight, we track the fraction of zero weights
\begin{equation}
\rho_{\mathcal D}=\frac1N\sum_{i=1}^N\delta_{w_{\infty,i},0},
\end{equation}
where $\delta$ is the Kronecker delta.
Both quantities are plotted in Fig.~\ref{fig:geometry-sparsity}.

Notice that in the thermodynamic limit, the mean absolute value $m$ identifies the same geometric distinction that underlies the fixed-point classification:
In the LASSO regime, $m=\kappa$, whereas for OLS and Bregman, $m<\kappa$.
The ridgeless estimator, on the other hand, does not exhibit any capacity saturation but shows a divergence similar to the self-overlap.

Geometrically, both LASSO and Bregman solutions are sparse due to the $\ell_1$ penalty~\cite{tibshirani1996regression,tibshirani2013lasso}: they have a nonzero fraction of zero weights, whereas the OLS and ridgeless solutions are dense.
In the thermodynamic limit, the implicit $\ell_1$ penalty in LASSO and the elastic-net formulation maps an interval of inputs to zero, giving
\begin{equation}
 \rho=\mathbb P\!\left(\operatorname{prox}_{\gamma V}(U)=0\right)=\mathbb P(|U|\leq\gamma).
\end{equation}
Within the LASSO regime, the level of sparsity increases with $\alpha$. 
In the Bregman regime, it can both increase and decrease as shown in Fig.~\ref{fig:geometry-sparsity}A and B.
We highlight that the peak of sparsity does not necessarily coincide with the interpolation threshold.

\subsection{Dependence on capacity}

\begin{figure}
\begin{center}
\includegraphics[width=0.8\columnwidth]{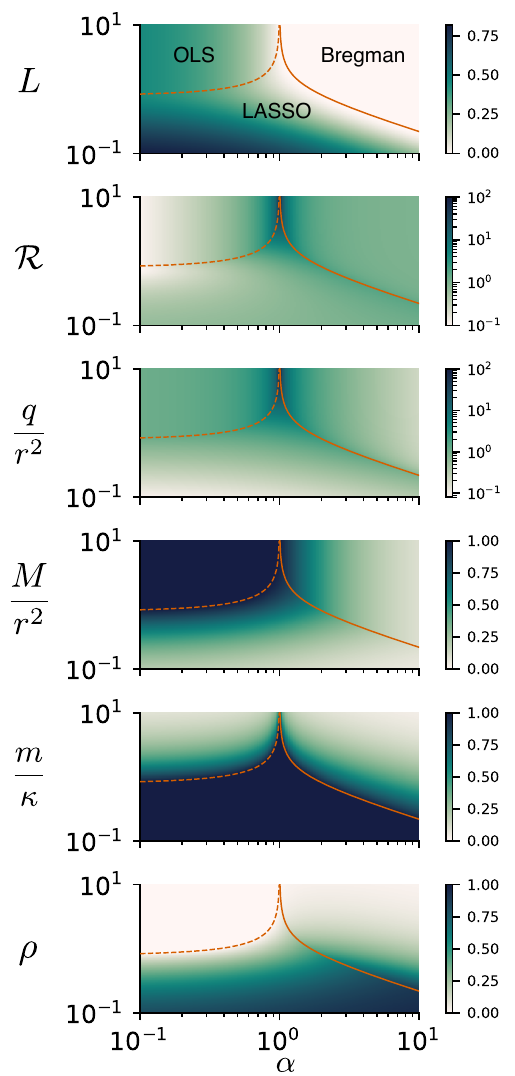} 
\caption{{\bf Observables in the thermodynamic limit.}
From top to bottom: training loss $L$, risk $\mathcal R$, self-overlap $q/r^2$, teacher overlap $M/r^2$, mean absolute weight $m/\kappa$, and zero-weight fraction $\rho$, as functions of $\alpha$ (horizontal axis) and $\kappa$ (vertical axis).
For all panels, $r=\sigma=1$.
The dashed and solid lines indicate the underparameterized and overparameterized branches of the critical capacity, respectively.
}
\label{fig:capacity-trends}
\end{center}
\end{figure}

Figure~\ref{fig:capacity-trends} shows the thermodynamic observables as a function of $\alpha$ and $\kappa$.
Increasing $\kappa$ narrows the LASSO interval and brings the interpolation threshold toward $\alpha=1$.
It also raises and sharpens the risk $\mathcal R$ and self-overlap $q$ peaks.
The teacher overlap $M$, on the other hand, saturates to $r^2$ before interpolation and has the same $1/\alpha$ decay after it.
The mean absolute weight $m$ is the most direct signature of the LASSO regime, showing how each solution reaches the capacity before becoming an interpolator.
Finally, the fraction of zero weights is reduced with increasing $\kappa$ and completely vanishes for ridgeless regression.

The convergence of the finite-capacity predictions to ridgeless regression can be understood from the mirror potential.
At fixed finite $N$ and finite weights,
\begin{equation}
 \Psi(w)=\frac{g_0^2}{2\kappa N}\|w\|_2^2
 \left[1+\mathcal O\!\left(\frac{\|w\|_1}{\kappa N}\right)\right]
\end{equation}
as $\kappa\to\infty$.
Notice that the overall multiplicative factor does not affect the selected estimator.
Therefore, for circuits initialized at zero weights, the Bregman selection approaches the minimum $\ell_2$-norm interpolator, recovering ridgeless regression and its interpolation singularity~\cite{hastie2022surprises}.
Notice that in this limit, Kirchhoff's law still governs the distribution of current, but the capacity restriction disappears and the learning metric $[JJ^T]^{-1}$ becomes Euclidean.

\section{Convergence times\label{sec:convergence}}
In addition to defining the fixed points and their learning performance, the finite capacity $\kappa$ also controls how quickly these solutions are reached.
Here we demonstrate that near the fixed points, the relaxation dynamics can be either exponential or algebraic at finite $N$.
The detailed derivations are contained in Appendix~\ref{sec:appendixconvergence}. 

In what follows we consider weight vectors close to the fixed point, assuming that all zero weights have converged and that the signs of the nonzero weights are fixed.
This assumption, made for analytical convenience, is also in agreement with numerical simulations.
We denote the support of the nonzero weights by $S$ and use $w$ to denote their values.
As we see next, a convenient scalar to characterize the convergence is the distance to the $\Omega_\kappa$ boundary,
\begin{equation}
    \epsilon = 1-\Vert w\Vert_1/(\kappa N)\geq0.
\end{equation}
Interior fixed points, such as OLS and Bregman, have $\epsilon_\infty>0$, while boundary points in the LASSO regime have $\epsilon_\infty = 0$.
In mirror time, the mobility (inverse of the metric) in Eq.~\eqref{eq:MDweightsmirrortime} restricted to $S$ is
\begin{equation}
    K(w)=[\nabla_w^2\Psi]_S^{-1}=\frac{\kappa N}{g_0^2}\epsilon AA^T,\qquad A=\mathbb I-\frac{wz^T}{\kappa N},
\end{equation}
with $z=\text{sign}(w)$ the fixed sign vector.
As shown in Appendix~\ref{sec:appendixconvergence}, close to the boundary of $\Omega_\kappa$, the mobility suppresses normal motion more strongly than tangential motion.

Interior fixed points have a vanishing loss gradient and a nonsingular mobility. Linearizing the dynamics therefore gives
\begin{equation}
    \frac{d\delta w}{ds}=-K_\infty H_S\delta w,
\end{equation}
where $\delta w = w-w_\infty$ and $H_S=X_S^TX_S/P$, with $X_S$ the design matrix restricted to $S$.
As shown in Appendix~\ref{sec:appendixconvergence}, the eigenvalues of $K_\infty H_S$ are nonnegative, so the perturbations $\delta w$ and their distances $\epsilon-\epsilon_\infty$ decay exponentially towards the fixed points, with rates given by the positive eigenvalues.

For LASSO fixed points, we decompose the motion along the normal and tangential coordinates.
Denoting the number of nonzero weights by $d=|S|=z^T z$ and the unit normal vector by $\hat n = z/\sqrt{d}$, we write
\begin{equation}
    w=\frac{\kappa N}{\sqrt d}(1-\epsilon)\hat n+u,\qquad \hat n^Tu=0,\qquad v=\frac{\sqrt d}{\kappa N}u.
\end{equation}
Eliminating the faster tangential motion gives the reduced normal equation
\begin{equation}
    \frac{d\epsilon}{ds}\approx\frac{\sqrt d}{g_0^2}\frac{\epsilon^3}{1+\|v_\infty\|_2^2}G_n,
\end{equation}
where $G_n=\hat n^T\nabla_wL_{\mathcal D}$ is the normal component of the gradient.
At a strict LASSO minimum in the orange region of Fig.~\ref{fig:summary_resistor_perceptron}E, the gradient does not vanish: $G_{n,\infty}<0$. Consequently,
\begin{equation}
    \frac{d\epsilon}{ds}\approx-a_s\epsilon^3,\qquad a_s=\frac{\sqrt d\,|G_{n,\infty}|}{g_0^2(1+\|v_\infty\|_2^2)}>0,
\end{equation}
yielding $\epsilon(s)\sim s^{-1/2}$.

\begin{figure}
\begin{center}
\includegraphics[width=\columnwidth]{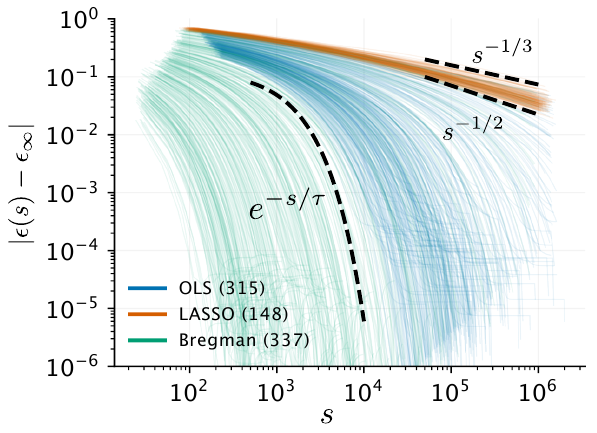} 
\caption{{\bf{Relaxation dynamics in mirror time.}}
Each curve shows $|\epsilon(s)-\epsilon_\infty|$, where $\epsilon(s)$ evolves according to finite-step mirror descent dynamics and $\epsilon_\infty$ is evaluated from the independently computed fixed-point minimization for the same dataset.
The simulations use $N=80$, $\kappa=1.26$, $r=\sigma=1$, zero initialization, and the same datasets as in Fig.~\ref{fig:thermodynamicObservables-numerics}A.
The legend indicates the number of realizations per regime (800 in total), which are identified through the fixed-point minimizations.
The dashed curves are guides to the power-law scalings and the exponential decay, with $\tau=1000$ chosen for display.}
\label{fig:relaxation}
\end{center}
\end{figure}

Additionally, there is a third relaxation regime at the critical capacity, at the boundary between the interior and boundary regimes, corresponding to the dashed and solid lines in Fig.~\ref{fig:summary_resistor_perceptron}E.
There the gradient vanishes and the next-order correction comes from the Hessian.
Removing the fast tangential motion leads to $G_n\approx -\kappa N h_{\text{eff}}\epsilon/\sqrt{d}$, where $h_{\text{eff}}=H_{nn}-H_{nt}H_{tt}^{-1}H_{tn}>0$ depends on the tangential and normal components of the Hessian $H_S$.
The normal motion then reads
\begin{equation}
    \frac{d\epsilon}{ds}\approx-b_s\epsilon^4,\qquad b_s=\frac{\kappa Nh_{\mathrm{eff}}}{g_0^2(1+\|v_\infty\|_2^2)}>0,
\end{equation}
yielding $\epsilon(s)\sim s^{-1/3}$.
Both relaxations, exponential and algebraic, agree with the mirror descent trajectories of finite-size systems shown in Fig.~\ref{fig:relaxation}.

To convert these results to physical time, we recall the transformation $ds/dt = \eta \kappa N \epsilon$. Then, by the chain rule we obtain an exponential relaxation for interior fixed points (OLS and Bregman), $\epsilon\sim t^{-1/3}$ for the bulk of the LASSO regime, and $\epsilon\sim t^{-1/4}$ for the boundaries between LASSO and interior points.
We highlight that these results do not require the assumption of a Gaussian design matrix, and that none of these algebraic scalings are found in finite realizations of a standard linear perceptron with gradient descent dynamics.
In the thermodynamic limit with Gaussian design, however,
the standard linear perceptron has an algebraic relaxation at the interpolation threshold $\alpha=1$~\cite{krogh1990dynamics}.

The algebraic relaxation implies that convergence to the fixed points takes infinite time, justifying our choice of solving the fixed-point minimizations in Sec.~\ref{sec:thermo}.
This slow relaxation explains the small yet finite discrepancies between this approach and running the mirror dynamics for long times (Appendix~\ref{sec:AppendixComparisonnumerics}).

\section{Discussion\label{sec:discussion}}

Physical learning networks learn by exploiting fundamental physical laws. In resistive systems, charge conservation translates into Kirchhoff's current law, unavoidably affecting the input-output transformation.
In this article, we have introduced one of the simplest incarnations of a linear perceptron made out of resistors and shown, through theory and simulations, how this physical constraint affects the learning dynamics, interpolation phenomena, and convergence times.
Our model isolates two major consequences of a physical implementation within an otherwise linear regression problem.
Kirchhoff's current law restricts effective weights to an $\ell_1$ ball and induces a non-Euclidean learning geometry, which is singular near its boundary.
The first effect determines whether the fixed point is OLS, LASSO, or an interpolator, and leads to an implicit regularization promoting sparse solutions.
The second selects interpolators that minimize the Bregman divergence and produces slow boundary relaxation.

Our findings are particularly relevant in the context of memristor~\cite{li2018efficient,zhang2023edge,caravelli2026self} and transistor~\cite{dillavou2024machine,dillavou2026double,dillavou2025understanding} technologies used for inference and training, where Kirchhoff's current law is an unavoidable constraint.
Using self-learning resistor networks, where learning is autonomous and distributed across the network, recent experimental work observed the double descent phenomenon in a network of 32 tunable gate voltages, using noisy binary classification~\cite{dillavou2026double}.
Their prediction error peaks well beyond the usual large-system classification threshold.
Our results, derived under minimal ideal conditions, suggest a simple mechanism by which the risk can peak at greater levels of overparameterization.
To confirm this, we need to take into account other experimental factors that may affect generalization: finite dynamical ranges of gate voltages, edge nonlinearities~\cite{dillavou2024machine}, device imperfections~\cite{dillavou2025understanding}, and data distributions beyond Gaussianity.
Moreover, the distinction between learning rules is also important.
Our analysis, based on gradient descent dynamics, formally describes its mirror descent extension and empirically captures its discontinuous-gradient version (Appendix~\ref{sec:AppendixComparisonnumerics}).
In general, however, learning rules encode an optimization geometry that can lead to different forms of implicit bias~\cite{gunasekar2018characterizing}.
It is likely that learning rules such as Coupled Learning~\cite{stern2021supervised}, used for the double descent observation, and Equilibrium Propagation~\cite{scellier2017equilibrium}, may change the nature of the fixed points, the phase diagram, and the convergence dynamics found in this article.
All these experimental considerations are important to extending the present results to hardware and will be the focus of future work.

On a practical note, we highlight two points.
First, we have shown that the implicit bias of using resistive systems translates into $\ell_1$ and $\ell_2$ regularizers. The former promotes sparse solutions, which are often sought for interpretability~\cite{tibshirani1996regression}.
This suggests that resistive systems may need less, or even no, explicit regularization in the training loss compared to artificial networks.
Second, the slow algebraic convergence of the LASSO regime need not be a major problem.
The capacity saturation requires $\Vert g\Vert_1\to\infty$, whereas a real circuit has bounded gate voltages.
Such bounds truncate the algebraic slowing and can lead to fixed points in a feasible training time.

On the theory side, we highlight some important connections and potential new directions.
Recent work has used dynamical mean-field theory to study noisy linear regression under stochastic gradient descent~\cite{li2026broken}.
They relate the interpolation singularity to a divergent susceptibility and critical slowing, and interpret the persistent response in the overparameterized regime as broken ergodicity and violation of a fluctuation-dissipation relation.
The unconstrained regression problem is the $\kappa\to\infty$ benchmark of our model, although with different dynamics.
Finite capacity moves the interpolation threshold, suppresses the singularity, and adds a geometric source of algebraic slowing.
Whether these response properties and dynamical behaviors persist in the presence of these physical ingredients remains an open question.
Additionally, understanding the dynamical behavior beyond the late-time convergence can also inform early stopping techniques and offer a new avenue for comparison with unconstrained linear regression~\cite{advani2020high}.

The resistor-based linear perceptron, having the simplest feed-forward architecture, is the building block of more complex systems.
Composing such perceptrons with nonlinear amplifiers can lead to Restricted Kirchhoff Machines~\cite{guzman2026unsupervised} and multilayered feed-forward networks~\cite{kendall2020training}.
Composed nonlinearities, however, render the replica approach more challenging as the overlaps across replicas are no longer scalar quantities but matrices or more complicated structures~\cite{barbier2026statistical}.
Fully recurrent architectures, such as grid networks~\cite{dillavou2024machine} and disordered networks~\cite{guzman2025microscopic}, even in the linear regime pose a different challenge, as changing one conductance alters the equilibrium voltages throughout the system.
Extending our analysis to these more complex scenarios is a natural next step.

Another relevant connection comes from the so-called double optimization problem.
Learning in resistor networks, as well as in elastic and fluid networks, amounts to solving a double optimization. Inference, the outcome of Kirchhoff's law, is equivalently the result of minimizing electrical power (or pseudopower), while learning is the minimization of the training loss.
This coupled minimization occurs at distinct time scales (inference much faster than training), in different spaces (node voltages versus edge conductances), and has been shown to leave interpretable spectral signatures in the electrical power and Hessian~\cite{stern2025physical,guzman2025microscopic}.
It remains to be seen whether the OLS, LASSO, and Bregman regimes have a distinctive spectral imprint on the physical landscape.

Fundamentally, our work shows that the mere use of resistors in an otherwise standard linear perceptron greatly impacts its learning solutions, generalization capabilities, and dynamics, demonstrating that learning carries the bias of its physical implementation.
This paper dealt with Kirchhoff's current law, a statement about charge conservation, but many other physical principles, such as momentum conservation and energy minimization, may be relevant in alternative platforms~\cite{altman2024experimental,stern2021supervised,kaiser2022hardware}.
Understanding how these properties affect physical systems used for inference and/or learning is a crucial step for deploying and adopting physical hardware beyond the digital computational paradigm~\cite{momeni2025training,wright2022deep,caravelli2026self} and can be a fruitful route for investigating learning in biological settings~\cite{manning2026perspective}.

\begin{acknowledgments}
This work is supported by the Junior Research Chair QBio program at the École Normale Supérieure, PSL.
The author used OpenAI's GPT-6 and GPT-6.1 models through Codex for assistance with simulation code, mathematical consistency checks, and proofreading. The code, checked and verified by the author, can be found in \cite{maguzj_2026_24193183}.
\end{acknowledgments}

\appendix

\section{Details on the resistor network\label{sec:appendixResistor}}
Here we provide the analytical expressions for the different maps and gradients used for the input-output relations and the learning dynamics of the circuit.

\subsection{Map between gate voltages and effective weights}
From Kirchhoff's law, we obtain the invertible map
\begin{equation}
    w(g) =\kappa N \frac{g}{g_0+\Vert g\Vert_1}, \quad\quad \Vert w\Vert_1<\kappa N,
\end{equation}
with inverse
\begin{equation}
g(w) = g_0\frac{w}{\kappa N-\Vert w\Vert_1}.
\end{equation}
Finite gate voltages therefore parameterize the $\ell_1$ ball of radius $\kappa N$. Notice that its boundary is approached only as the gate voltages diverge.

We compute the Jacobian at the differentiable points of the map, i.e., for nonzero effective weights, so that $z=\nabla_w\Vert w\Vert_1=\text{sign}(w)$.
Introducing $\Delta \equiv \kappa N-\Vert w\Vert_1$, we have the following expressions for the Jacobian $J$ and its inverse:
\begin{align}
J&\equiv \frac{dw}{dg} =\frac{\Delta}{g_0}\left(\mathbb I-\frac{wz^T}{\kappa N}\right),\label{eq:jacobian}\\
J^{-1}&\equiv\frac{dg}{dw}=\frac{g_0}{\Delta}\left(\mathbb I+\frac{wz^T}{\Delta}\right).
\end{align}
For completeness, we also write the mobility and its inverse, the metric:
\begin{align}
JJ^T&=\frac{\Delta^2}{g_0^2}\left(\mathbb I-\frac{(wz^T+zw^T)}{\kappa N}+\frac{z^Tz ww^T }{(\kappa N)^2}\right),\label{eq:mobility}\\
[JJ^T]^{-1}&=\frac{g_0^2}{\Delta^2}\left(\mathbb I+\frac{(wz^T+zw^T)}{\Delta}+\frac{\Vert w\Vert_2^2 zz^T }{\Delta^2}\right).\label{eq:mobility-1}
\end{align}

\subsection{Equivalence with mirror potential}
The mirror potential $\Psi(w)$ and its derivatives read
\begin{align}
\Psi &=\frac{g_0^2\Vert w\Vert_2^2}{2\Delta},\\
\nabla_w\Psi&=g_0^2\left(\frac{w}{\Delta}+\frac{\Vert w\Vert_2^2 z}{2\Delta^2}\right),\label{eq:gradPsi}\\
\nabla_w^2\Psi&=g_0^2\left(\frac{\mathbb I}{\Delta}+\frac{(wz^T+zw^T)}{\Delta ^2}+\frac{\Vert w\Vert^2_2zz^T}{\Delta^3}\right)\nonumber\\
&=\Delta [J J^T]^{-1},
\end{align}
where in the last line we identified the metric of Eq.~\eqref{eq:mobility-1}. With $ds/dt=\eta \Delta$, the weight dynamics arising from gradient descent in voltage space become
\begin{equation}
\frac{dw}{ds}=-[\nabla_w^2\Psi]^{-1}\nabla_wL_{\mathcal D}.
\label{eq:mobility-2}
\end{equation}

\subsection{Mirror descent dynamics and the inverse mirror map}
We recall the mirror descent dynamics introduced in Eq.~\eqref{eq:mirrorgradientflow}:
\begin{equation}
\frac{d\theta}{ds}=-\nabla_wL, \qquad \theta\in\partial\Psi(w),
\end{equation}
where $\theta\in\partial\Psi(w)$ indicates that $\theta$ is a subgradient of $\Psi(w)$, reducing to $\theta = \nabla_w\Psi(w)$ wherever $\Psi$ is differentiable and thus recovering Eq.~\eqref{eq:mobility-2} obtained for nonzero weights.
Even though the dynamics of $\theta$ are set, we still need to extend the inverse map from $\theta$ to $w$ whenever there is at least one zero weight.
The extension to zero weights relies on the convex conjugate potential defined by 
\begin{equation}
\Psi^\star(\theta)=\sup_{\|w\|_1<\kappa N}
\left[\theta^Tw-\Psi(w)\right].
\end{equation}
The maximizing weight is unique and satisfies $w=\nabla_\theta\Psi^\star(\theta)$. This formulation remains valid at zero weights, without requiring the gradient of $\Psi(w)$.

To compute the inverse map explicitly, we generalize the gradient of Eq.~\eqref{eq:gradPsi} and write
\begin{equation}
\theta=\frac{g_0^2}{\Delta}w+az,
\label{eq:explicittheta}
\end{equation}
where $a=g_0^2\|w\|_2^2/(2\Delta^2)$ and $z\in\partial\Vert w\Vert_1$ is a subgradient.
This last expression implies $z_i=\text{sign}(w_i)$ when $w_i\neq0$ and $z_i\in[-1,1]$ when $w_i=0$. 
For $w_i\neq0$, we have 
\begin{equation}
    \theta_i = \text{sign}(w_i)\left(\frac{g_0^2}{\Delta}|w_i|+a\right),
\end{equation}
so $\text{sign}(\theta_i)=\text{sign}(w_i)$ and $|\theta_i|=\frac{g_0^2}{\Delta}|w_i|+a$.
Therefore, $|\theta_i|>a$ and
\begin{equation}
    w_i = \frac{\Delta}{g_0^2}\text{sign}(\theta_i)(|\theta_i|-a).
\end{equation}
For $w_i=0$, Eq.~\eqref{eq:explicittheta} reduces to 
\begin{equation}
\theta_i =a z_i
\end{equation}
and therefore $|\theta_i|\leq a$.
Combining both cases, we arrive at
\begin{equation}
    w_i = \frac{\Delta}{g_0^2}\text{sign}(\theta_i)(|\theta_i|-a)_+.
\end{equation}
Equivalently,
\begin{equation}
    w = \frac{\Delta}{g_0^2}S_a(\theta),
    \label{eq:wsoftthreshold}
\end{equation}
where $S_a(x)_i = \text{sign}(x_i)(|x_i|-a)_+$ is the componentwise soft-thresholding function.
Notice that we still need to determine $a$ and $\Delta$ in terms of $\theta$.

Taking the squared norm of~\eqref{eq:wsoftthreshold} gives
\begin{equation}
    \Vert w\Vert_2^2 = \frac{\Delta^2}{g_0^4}\Vert S_a(\theta)\Vert_2^2,
\end{equation}
leading to the scalar equation
\begin{equation}
    a = \frac{\Vert S_a(\theta)\Vert_2^2}{2g_0^2}.
    \label{eq:a}
\end{equation}
The solution is unique as the left-hand side increases with $a$ and the right-hand side is continuous and nonincreasing.
Taking the $\ell_1$ norm of~\eqref{eq:wsoftthreshold} leads to
\begin{equation}
    \Vert w\Vert_1 = \frac{\Delta}{g_0^2}\Vert S_a(\theta)\Vert_1,
\end{equation}
from which we get
\begin{equation}
    \Delta = \frac{\kappa N g_0^2}{g_0^2+\Vert S_a(\theta)\Vert_1}.
    \label{eq:Delta}
\end{equation}
Inserting~\eqref{eq:Delta} into Eq.~\eqref{eq:wsoftthreshold}, we obtain the inverse map
\begin{equation}
    w = \frac{\kappa N S_a(\theta)}{g_0^2+\Vert S_a(\theta)\Vert_1}, 
    \label{eq:appendixsoftthreshold}
\end{equation}
with $a$ being the unique solution of Eq.~\eqref{eq:a}.

Finally, we highlight that for nonzero weights, differentiating the inverse map gives
\begin{equation}
\nabla_\theta^2\Psi^\star=[\nabla_w^2\Psi]^{-1}
 =\frac{JJ^T}{\Delta}.
\end{equation}
For a fixed sparse support, this identity applies to the restriction of $\Psi$ to the nonzero weights.

\begin{widetext}
\section{Replica calculations\label{sec:appendixReplica}}
Here we compute the limiting risk, loss, and overlaps as $N,P\rightarrow \infty$ at fixed $\alpha=N/P$ using replicas. We refer the reader to Refs.~\cite{watkin1993statistical,seung1992statistical} for thorough reviews of the topic.
We first recall that for a finite dataset, the observables are
\begin{align}
\mathcal R_{\mathcal D}&=q_{\mathcal D}-2M_{\mathcal D}+r_{\mathcal D}^2,
&L_{\mathcal D}&=\frac{\|Xw_\infty-y\|_2^2}{2P},\\
q_{\mathcal D}&=\frac{\|w_\infty\|_2^2}{N},
&M_{\mathcal D}&=\frac{w_\infty^Tw^\star}{N},\\
m_{\mathcal D}&=\frac{\|w_\infty\|_1}{N},
&r_{\mathcal D}^2&=\frac{\|w^\star\|_2^2}{N},\\
\rho_{\mathcal D}
&=\frac1N\sum_{i=1}^N\delta_{w_{\infty,i},0},
\end{align}
and their limiting values are denoted without $\mathcal D$.
In the derivation, we first consider a general teacher whose empirical distribution converges to the distribution of a scalar random variable $W^\star$, with $\mathbb E[(W^\star)^2]=r^2$.
Later on, we treat the specific Gaussian case used in the main text.

We recall the general estimator in Eq.~\eqref{eq:generalminimization}:
\begin{equation}
    \hat w_{\lambda}=\arg\min_w \left\{L_\mathcal D(w)+\frac{\lambda}{N}\sum_i^NV(w_i)\right\},
\end{equation}
where $\lambda$ and $V$ define the minimization constraints of each learning regime.
For each estimator, we introduce its Gibbs distribution over the extensive objective function at temperature $1/\beta$,
\begin{equation}
    p_\beta(w|\mathcal D)=\exp\left[-\beta\left(cN L_{\mathcal D}(w)+\lambda\sum_{i=1}^NV(w_i)\right)\right]/\mathcal Z_\beta(c),    
\end{equation}
with $c$ a dimensionless parameter set to one after differentiation, and
\begin{equation}
\mathcal Z_\beta(c)=\int_{\mathbb R^N}dw\,\exp\left[-\beta\left(cN L_{\mathcal D}(w)+\lambda\sum_{i=1}^NV(w_i)\right)\right].
\end{equation}
The Gibbs distribution concentrates on the minimizing configurations as $\beta\to\infty$ and $c=1$.
The quenched free-energy density is
\begin{equation}
f_\beta(c)=-\lim_{N\to\infty}\frac{1}{\beta N}\mathbb E_{X,\xi}[\log\mathcal Z_\beta(c)]
 =-\frac{1}{\beta}\lim_{n\to0}\frac{1}{n}
 \lim_{N\to\infty}\frac{1}{N}\log\mathbb E_{X,\xi}\mathcal Z_\beta(c)^n,
\label{eq:freeenergy}
\end{equation}
where in the last equality we used the replica trick, $\mathbb E_{X,\xi}[\log\mathcal Z_\beta]=\lim_{n\rightarrow 0}\log \mathbb E[\mathcal Z_\beta^n]/n$, and exchanged the limits. 
Denoting the weight configuration for replica $a$ by $w^a$ and writing $Dw=\prod_{a,i}dw_i^a$, we have
\begin{equation}
\mathbb E_{X,\xi}[\mathcal Z_\beta(c)^n]
 =\int Dw\,\mathbb E_{X,\xi}
    \exp\left[-\beta cN\sum_{a=1}^nL_{\mathcal D}(w^a)\right]\,
 \exp\left[-\beta\lambda\sum_{a=1}^n\sum_{i=1}^NV(w_i^a)\right].
\label{eq:expectationpartition}
\end{equation}
Notice that the regularization term is independent of $X$ and
$\xi$ and can therefore be taken outside the disorder expectation.
Moving forward, we simplify the notation and remove the explicit limits of sums and products, implying that $a$ runs from $1$ to $n$ and $i$ from $1$ to $N$.

To compute the expectation inside Eq.~\eqref{eq:expectationpartition}, we introduce the residuals for each training sample,
\begin{equation}
u_\mu^a=y_\mu-\sum_iX_{\mu i}w_i^a=\xi_\mu +\sum_iX_{\mu i}(w_i^\star-w_i^a),
\end{equation}
where $\mu$ runs from $1$ to $P$.
The residuals are Gaussian with covariance
\begin{equation}
    C_{ab}=\mathbb E_{X,\xi}[u^a_\mu u^b_\mu]=\sigma^2+\frac{1}{N}(w^a-w^\star)^T(w^b-w^\star).
\end{equation}
Independence across samples gives
\begin{align}
\mathbb E_{X,\xi}\exp\left[-\beta cN\sum_aL_{\mathcal D}(w^a)\right]&=\prod_{\mu=1}^P\mathbb E_{u_\mu}\exp\left[-\frac{\beta c\alpha}{2}\sum_a(u_\mu^a)^2\right]\nonumber\\
&=\det(\mathbb I_n+\beta c\alpha C)^{-P/2}\nonumber\\
&=\exp\left[-\frac{N}{2\alpha}\log\det(\mathbb I_n+\beta c\alpha C)\right],
\end{align}
where we used $P=N/\alpha$. Thus, Eq.~\eqref{eq:expectationpartition} reads
\begin{equation}
\mathbb E_{X,\xi}[\mathcal Z_\beta(c)^n]
 =\int Dw\,\exp\left[-\frac{N}{2\alpha}\log\det(\mathbb I_n+\beta c\alpha C)
 -\beta\lambda\sum_{a,i}V(w_i^a)\right].
\label{eq:expectationpartition2}
\end{equation}
The covariance matrix depends on the replicas through
\begin{equation}
Q_{ab}=\frac{w^a\cdot w^b}{N},\qquad
M_a=\frac{w^a\cdot w^\star}{N},\qquad
C_{ab}=\sigma^2+r^2-M_a-M_b+Q_{ab}.
\end{equation}
We impose these overlaps with Fourier representations of the delta functions:
\begin{equation}
1=\frac{N}{2\pi i}\int_{\mathbb R}dQ_{ab}\int_{i\mathbb R}d\widetilde Q_{ab}
 \exp\left[N\widetilde Q_{ab}Q_{ab}-\widetilde Q_{ab}w^a\cdot w^b\right],
\end{equation}
and analogous expressions for $M_a$ and $\widetilde M_a$.
Inserting these identities into Eq.~\eqref{eq:expectationpartition2}, the replicated partition function reads
\begin{equation}
      \mathbb E_{X,\xi}[\mathcal Z_\beta(c)^n] \propto \int DQ\,DM\,D\widetilde Q\,D\widetilde M\,e^{NS_{n,N}},
      \label{eq:expectationpartition3}
\end{equation}
where $DQ=\prod_{a\leq b}dQ_{ab}$ and $DM=\prod_adM_a$, with analogous definitions for the conjugate variables. The action is
\begin{equation}
S_{n,N}=-\frac{1}{2\alpha}\log\det(\mathbb I_n+\beta c\alpha C(Q,M))
 +\sum_{a\leq b}\widetilde Q_{ab}Q_{ab}+\sum_a\widetilde M_aM_a
 +\frac{1}{N}\sum_i\log\mathcal I_n(w_i^\star),
\end{equation}
with
\begin{align}
    \mathcal I_n(w_i^\star, \widetilde Q,\widetilde M)=\int Dw\, \exp\left[-\beta\lambda\sum_aV(w^a) -\sum_{a\leq b}\widetilde Q_{ab}w^aw^b -w_i^\star\sum_a\widetilde M_aw^a\right].
    \label{eq:I}
\end{align}
The action is intensive in $N$ and converges in the large-$N$ limit to
\begin{equation}
S_n=-\frac{1}{2\alpha}\log\det(\mathbb I_n+\beta c\alpha C(Q,M))
 +\sum_{a\leq b}\widetilde Q_{ab}Q_{ab}+\sum_a\widetilde M_aM_a
 +\mathbb E_{W^\star}[\log\mathcal I_n(W^\star)].
\label{eq:action}
\end{equation}
Evaluating the integral~\eqref{eq:expectationpartition3} at the saddle point of $S_n$ leads to the following free-energy density (up to irrelevant prefactors):
\begin{equation}
f_\beta=-\frac{1}{\beta}\lim_{n\to0}\frac{1}{n}\operatorname{extr}S_n.
\label{eq:freenergy2}
\end{equation}

\subsection{Replica-symmetric ansatz}
We use the following replica-symmetric ansatz for the overlaps and their conjugates:
\begin{equation}
\begin{aligned}
Q_{ab}&=\begin{cases} 
      q & ,a\neq b, \\
      q+\chi/\beta &,a=b,
   \end{cases}       &\quad\quad\quad  \widetilde Q_{ab}&=\begin{cases} 
      -\beta^2\hat\chi & ,a\neq b, \\
      \beta \hat Q/2-\beta^2\hat\chi/2 & ,a=b, 
   \end{cases}  \\
    M_a& =M,  & \quad\quad\quad \widetilde M_a & =-\beta \hat M.
\end{aligned}
\label{eq:change_var}
\end{equation}
The covariance becomes
\begin{equation}
    C=\frac{\chi}{\beta}\mathbb I+(\sigma^2+r^2-2M+q)\bm 1\bm 1^T,
\end{equation}
where $\bm 1$ is the $n$-dimensional vector of ones. The eigenvalues of the matrix $\mathbb I+\beta c\alpha C$ are $1+c \alpha \chi$ with multiplicity $n-1$, and $1+c \alpha \chi+n\beta c \alpha(\sigma^2+r^2-2M+q)$; thus
\begin{align}
-\frac{1}{2\alpha}\log\det (\mathbb I+\beta c \alpha C) &= -\frac{n}{2\alpha}\log(1+c \alpha \chi)-\frac{1}{2\alpha}\log \left(1+\frac{n\beta c\alpha(\sigma^2+r^2-2M+q)}{1+c\alpha \chi}\right)\nonumber\\
&=-n\left(\frac{\log(1+c\alpha\chi)}{2\alpha}+\frac{\beta c(\sigma^2+r^2-2M+q)}{2(1+c\alpha \chi)}\right)+\mathcal O(n^2).
\end{align}
The second and third terms of Eq.~\eqref{eq:action} are
\begin{align}
    \sum_{a\leq b}\tilde Q_{ab}Q_{ab}+\sum_a\tilde M_a M_a=&n\left(\frac{\beta \hat Qq}{2}+\frac{\hat Q\chi}{2}-\frac{\beta\hat \chi\chi}{2}-\beta \hat MM\right)-n^2\frac{\beta^2\hat\chi q}{2}.
\end{align}
For the last term of Eq.~\eqref{eq:action}, we use the Hubbard-Stratonovich transformation to decouple the replicas and turn the $n$-dimensional integral $\mathcal I_n$ into a scalar expectation over $Z\sim\mathcal N(0,1)$:
\begin{align}
    \mathcal I_n(W^\star) &= \int\!\! Dw\,\exp\left[-\beta\lambda\sum_a V(w^a)-\frac{\beta\hat Q}{2}\sum_a(w^a)^2+\frac{\beta^2\hat\chi}{2}\sum_{a,b}w^aw^b+W^\star\beta\hat M\sum_aw^a\right] \nonumber\\
    &=\int\!\! dz\frac{e^{-z^2/2}}{\sqrt{2\pi}} \left(\int dw \exp\left[-\beta\left(\lambda V(w)+\frac{\hat Q}{2}w^2-(\hat MW^\star+\sqrt{\hat \chi}z)w\right)\right]\right)^n\nonumber\\
    &=\mathbb E_Z\left[ \left(\int dw \,\exp\left[-\beta\left(\lambda V(w)+\frac{\hat Q}{2}w^2-(\hat MW^\star+\sqrt{\hat \chi}Z)w\right)\right]\right)^n\right].
\end{align}
To first order in $n$, we have
\begin{equation}
    \log \mathcal I_n(W^\star) =n\mathbb E_Z\left[\log\int dw \exp\left[-\beta\left(\lambda V(w)+\frac{\hat Q}{2}w^2-(\hat MW^\star+\sqrt{\hat \chi}Z)w\right)\right] \right]+\mathcal O(n^2).
\end{equation}
Gathering all these results, the action becomes $S_n = ns_\beta+\mathcal O(n^2)$ with
\begin{align}
    s_\beta=&-\frac{\log(1+c\alpha\chi)}{2\alpha}-\frac{\beta c(\sigma^2+r^2-2M+q)}{2(1+c\alpha\chi)}+\frac{\beta\hat Qq}{2}+\frac{\hat Q\chi}{2}-\frac{\beta\hat\chi \chi}{2}-\beta\hat MM\nonumber \\
    &+\mathbb E_{W^\star, Z}\left[\log\int dw \exp\left[-\beta\left(\lambda V(w)+\frac{\hat Q}{2}w^2-(\hat MW^\star+\sqrt{\hat \chi}Z)w\right)\right]\right].
\end{align}
Inserting this last expression into the free-energy density~\eqref{eq:freenergy2}, we get
\begin{equation}
    f_\beta = -\frac{1}{\beta} \operatorname{extr} s_\beta.
\end{equation}
Finally, taking the limit $\beta\to\infty$ yields $f_0(c)=\operatorname{extr}\mathcal F(c)$, with
\begin{align}
\mathcal F(c)=&\frac{c(\sigma^2+r^2-2M+q)}{2(1+c\alpha\chi)}
 -\frac{\hat Qq}{2}+\frac{\hat\chi\chi}{2}+\hat MM+\mathbb E_{W^\star,Z}\min_w
\left[\lambda V(w)+\frac{\hat Qw^2}{2}
 -(\hat MW^\star+\sqrt{\hat\chi}Z)w\right]\nonumber\\
 =&\frac{c(\sigma^2+r^2-2M+q)}{2(1+c\alpha\chi)}
 -\frac{\hat Qq}{2}+\frac{\hat\chi\chi}{2}+\hat MM+\mathbb E_{W^\star,Z}
\left[\lambda V(\hat W)+\frac{\hat Q\hat W^2}{2}
 -(\hat MW^\star+\sqrt{\hat\chi}Z)\hat W\right],
\label{eq:appendixVariationalFreeEnergy}
\end{align}
where, for convenience, in the last line we used the minimizer
\begin{equation}
    \hat W=\arg\min_w\left\{\lambda V(w)+\frac{\hat Qw^2}{2}-\left(\hat MW^\star+\sqrt{\hat \chi}Z\right)w\right\}.
    \label{eq:scalarMinimizerhatW}
\end{equation}
\end{widetext}

\subsection{Saddle-point equations}
Setting the gradient of $\mathcal F(c)$ with respect to the overlaps and their conjugates to zero, and evaluating at $c=1$, we obtain the following set of self-consistent relations

\begin{align}
    \hat Q&=\frac{1}{1+\alpha \chi },
    \label{eq:saddle1}\\
    \hat M&=\frac{1}{1+\alpha\chi},
    \label{eq:saddle2}\\
    \hat \chi&=\frac{\alpha(\sigma^2+r^2-2M+q)}{(1+\alpha \chi)^2},
    \label{eq:saddle3}\\
    q&=\mathbb E_{W^\star,Z}\left[\hat W^2\right],\\
    M&=\mathbb E_{W^\star,Z}\left[W^\star\hat W\right],\\
    \chi & = \frac{\mathbb E_{W^\star, Z}\left[Z \hat W\right]}{\sqrt{\hat \chi}}.
\end{align}
We further reduce this set of equations by completing the square in the scalar minimization of Eq.~\eqref{eq:scalarMinimizerhatW} and identifying the proximal map
\begin{align}
    \hat W &= \arg\min_w\left\{\lambda V(w)+\frac{\hat Qw^2}{2}-\left(\hat MW^\star+\sqrt{\hat \chi}Z\right)w\right\}\nonumber\\
    &= \arg\min_w\left\{\frac{\lambda }{\hat Q}V(w)+\frac{1}{2}\left(w-\frac{\hat MW^\star+\sqrt{\hat\chi}Z}{\hat Q}\right)^2\right\}\nonumber\\
    &= \arg\min_w\left\{\gamma V(w)+\frac{1}{2}\left(w-U\right)^2\right\}\nonumber\\
    &=\text{prox}_{\gamma V}(U),
    \label{eq:proximalmap}
\end{align}
with 
\begin{equation}
 U=\frac{\hat M W^\star+\sqrt{\hat \chi}Z}{\hat Q}=W^\star+\tau Z,
\end{equation}
$\gamma = \lambda/\hat Q$, and $\tau^2 = \hat\chi/\hat Q^2$.
We eliminate $\hat Q=\hat M$, $\hat \chi$, and $\chi$ by noting that a direct Gaussian integration by parts gives
\begin{equation}
    \mathbb E_{Z}[Z\hat W]=\mathbb E_Z\left[\frac{\partial\hat W}{\partial Z}\right] = \frac{\sqrt{\hat\chi}}{\hat Q}\mathbb E_Z\left[\text{prox}'_{\gamma V}(U)\right].
\end{equation}
Then, the reduced set of self-consistent relations becomes
\begin{align}
    U&=W^\star+\tau Z,
    \label{eq:r1}\\
    \hat W &= \text{prox}_{\gamma V}(U),
    \label{eq:r2}\\
    q&=\mathbb E_{W^\star,Z}\left[\hat W^2\right],
    \label{eq:r3}\\
    M&=\mathbb E_{W^\star,Z}\left[W^\star \hat W\right],
    \label{eq:r4}\\
    r^2&=\mathbb E_{W^\star}\left[(W^\star)^2\right],
    \label{eq:r5}\\
    \mathcal R&=q-2M+r^2,
    \label{eq:r6}\\
    \tau^2&=\alpha(\sigma^2+\mathcal R),
    \label{eq:r7}\\
    D&=\mathbb E_{W^\star,Z}\left[\text{prox}'_{\gamma V}(U)\right],
    \label{eq:r8}\\
    \gamma&=\frac{\lambda}{1-\alpha D},
    \label{eq:r9}
\end{align}
with the enslaved overlaps $\hat Q = 1-\alpha D$ and $\chi = D/(1-\alpha D)$.

The training loss follows by differentiating $\mathcal F(c)$ with respect to $c$, giving
\begin{equation}
L=\left.\frac{df_0}{dc}\right|_{c=1}
 =\frac{\sigma^2+\mathcal R}{2(1+\alpha\chi)^2}
 =\frac12(1-\alpha D)^2(\sigma^2+\mathcal R).
\end{equation}
The remaining first absolute moment is
\begin{equation}
    m=\mathbb E_{W^\star,Z}\left[|\hat W|\right],
\end{equation}
and the fraction of zero weights becomes
\begin{equation}
    \rho = \mathbb E_{W^\star, Z}\left[\delta_{\hat W,0}\right].
\end{equation}

\subsection{Gaussian teacher\label{sec:AppendixGaussianTeacher}}
The assumption of a Gaussian teacher, used in the main text, further simplifies the previous set of self-consistent relations.
For $W^\star \sim\mathcal N(0,r^2)$ with $r>0$, $U$ becomes Gaussian, $U\sim\mathcal N(0,\Sigma^2)$, with $\Sigma^2=r^2+\tau^2$.
Using the conditional mean $\mathbb E_{W^\star|U=u}[W^\star]=r^2 u/\Sigma^2$ and Gaussian integration by parts gives
\begin{equation}
M=\frac{r^2}{\Sigma^2}\mathbb E_U[U\operatorname{prox}_{\gamma V}(U)]
 =r^2\mathbb E_U[\operatorname{prox}_{\gamma V}'(U)].
\end{equation}
Therefore, $D=M/r^2$, and the equations used in the main text are
\begin{align}
    q&=\mathbb E_{U}\left[\text{prox}_{\gamma V}(U)^2\right],
    \label{eq:g1}\\
    M&=r^2\mathbb E_U\left[\text{prox}_{\gamma V}'(U)\right],
    \label{eq:g2}\\
    \mathcal R&=q-2M+r^2,
    \label{eq:g3}\\
    \Sigma^2&=r^2+\alpha(\sigma^2+\mathcal R),
    \label{eq:g4}\\
    \gamma&=\frac{\lambda}{1-\alpha M/r^2},
    \label{eq:g5}\\
    L&=\frac12\left(1-\frac{\alpha M}{r^2}\right)^2(\sigma^2+\mathcal R),\label{eq:g6}\\
    m&=\mathbb E_U[|\operatorname{prox}_{\gamma V}(U)|],\label{eq:g7}\\
    \rho&= \mathbb E_{U}\left[\delta_{\operatorname{prox}_{\gamma V}(U),0}\right].\label{eq:g8}
\end{align}
The explicit Gaussian integrals for each regime and the basis-pursuit capacity are given in Appendix~\ref{sec:appendixMinimizerEquations}.

\section{Self-consistent relations applied to each minimizer\label{sec:appendixMinimizerEquations}}
Here we evaluate the scalar equations of Appendix~\ref{sec:AppendixGaussianTeacher} for each learning regime.
Throughout this section we denote $\zeta =\gamma/\Sigma$.

\subsection{Ordinary Least Squares}
Here $\alpha<1$, $\lambda=0$, and the proximal map is the identity. Equations~\eqref{eq:g1}--\eqref{eq:g8} give
\begin{align}
q&=\Sigma^2=r^2+\frac{\sigma^2\alpha}{1-\alpha},\\
M&=r^2,\\
\mathcal R&=\frac{\sigma^2\alpha}{1-\alpha},\label{eq:riskgaussianOLS}\\
\gamma&=0,\\
L&=\frac{\sigma^2}{2}(1-\alpha),\label{eq:lossgaussianOLS}\\
\rho&=0.
\end{align}
In this regime, the risk and loss agree with the ordinary least-squares benchmark~\cite{krogh1992generalization,hastie2022surprises}, which can be obtained without the replica calculation or a Gaussian teacher assumption.
A direct calculation expresses the risk and training error in terms of spectral properties of Wishart matrices.
Indeed, for a fixed full-rank $X$,
\begin{equation}
\hat w_{\mathrm{OLS}}-w^\star=(X^TX)^{-1}X^T\xi,
\end{equation}
and averaging over the label noise gives
\begin{equation}
\mathbb E_\xi[\mathcal R_{\mathcal D}\mid X,w^\star]
 =\frac{\sigma^2}{N}\operatorname{Tr}[(X^TX)^{-1}].
\end{equation}
For the Gaussian design matrix, averaging this trace over $X$ yields
\begin{equation}
\mathbb E_{X,\xi}[\mathcal R_{\mathcal D}\mid w^\star]
 =\frac{\sigma^2N}{P-N-1},\qquad P>N+1,
\end{equation}
and the limit $N,P\to\infty$ at fixed $\alpha<1$ corresponds to Eq.~\eqref{eq:riskgaussianOLS}.

For the training loss, let $P_X =X(X^TX)^{-1}X^T$ be the orthogonal projector onto the column space of $X$.
Since $(I-P_X)^2 = I-P_X$,
\begin{align}
\mathbb E_\xi[L_{\mathcal D}(\hat w_{\mathrm{OLS}})\mid X,w^\star]
 &=\frac{\sigma^2}{2P}\operatorname{Tr}(I-P_X)\nonumber\\
 &=\frac{\sigma^2}{2}\left(1-\alpha\right),
\end{align}
corresponding to Eq.~\eqref{eq:lossgaussianOLS}.
Notice that this identity is exact at finite $P\geq N$.

Finally, while the risk and loss expressions do not require a Gaussian teacher, $m$ does depend on its distribution. 
For the Gaussian teacher,
\begin{equation}
m_{\mathrm{OLS}}=\sqrt{\frac{2}{\pi}}
\sqrt{r^2+\frac{\sigma^2\alpha}{1-\alpha}},
\label{eq:mOLSgaussian}
\end{equation}
and the OLS solution is the fixed point of the learning dynamics when $\kappa>m_{\mathrm{OLS}}$ in the thermodynamic limit.

\subsection{LASSO}
Here $V(w)=|w|$ and $\lambda$ is chosen to impose $m=\kappa$.
The proximal map is the soft-thresholding map, already encountered in Eq.~\eqref{eq:wsoftthreshold}:
\begin{equation}
\text{prox}_{\gamma V}(U) = S_\gamma(U)= \text{sign}(U)(|U|-\gamma)_+.
\end{equation}
To compute the overlaps, we introduce the following functions:
\begin{align}
    \phi(x) &= \frac{e^{-x^2/2}}{\sqrt{2\pi}},\\
    Q(x) & =\int_x^\infty\phi(x')dx',
\end{align}
and the variable $\zeta=\gamma/\Sigma$.
Using $U=\Sigma Z$ with $Z\sim\mathcal N(0,1)$, direct integration gives
\begin{align}
q&=2\Sigma^2\int_\zeta^\infty\phi(x)(x-\zeta)^2\,dx\nonumber\\
 &=2\Sigma^2\big[(1+\zeta^2)Q(\zeta)-\zeta\phi(\zeta)\big].
\label{eq:lassoq}
\end{align}
Since the derivative of the proximal map is $\Theta(|U|-\gamma)$ almost everywhere, with $\Theta$ the Heaviside function, direct integration gives
\begin{align}
M&=2r^2Q(\zeta),\\
m&=2\Sigma\big[\phi(\zeta)-\zeta Q(\zeta)\big],\label{eq:mLASSOGaussian}\\
\mathcal R&=q-4r^2Q(\zeta)+r^2,\\
L&=\frac12[1-2\alpha Q(\zeta)]^2(\sigma^2+\mathcal R),
\label{eq:lossLASSOGaussian}\\
\rho&=1-2Q(\zeta).
\end{align}
Inserting these expressions into Eq.~\eqref{eq:g4} determines the variance:
\begin{equation}
\Sigma^2(\zeta)=
\frac{(1+\alpha)r^2+\alpha\sigma^2-4\alpha r^2Q(\zeta)}
{1-2\alpha[(1+\zeta^2)Q(\zeta)-\zeta\phi(\zeta)]}.
\label{eq:appendixLassoVariance}
\end{equation}

\begin{figure}
\begin{center}
\includegraphics[width=\columnwidth]{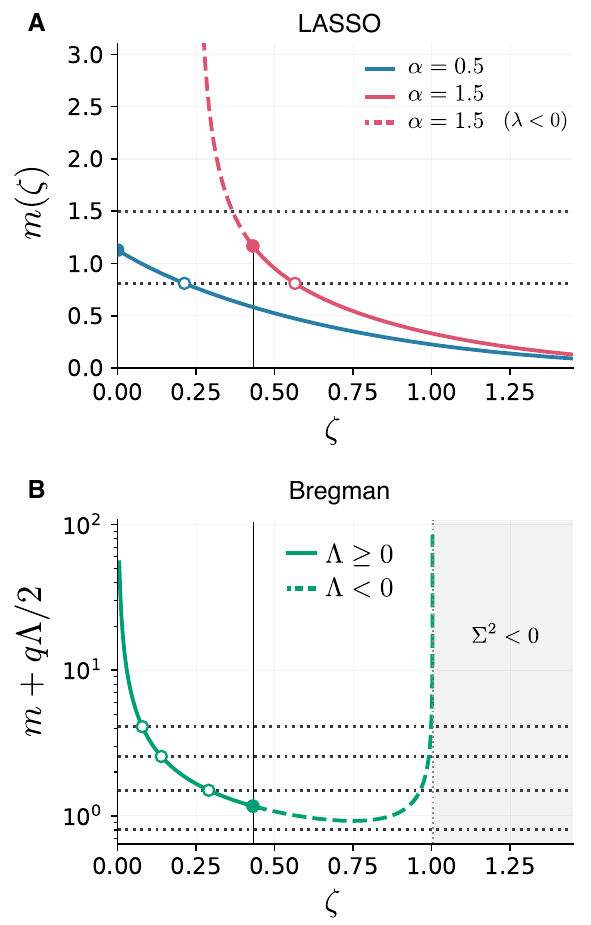} 
\caption{{\bf Closure relations for LASSO and Bregman.}
{\bf A.} For LASSO, the $\zeta$ that satisfies the self-consistent equations is the intersection (white disk) between $m(\zeta)$ and a dotted horizontal line set at $\kappa$.
Here we show two curves, in the underparameterized ($\alpha=0.5$) and overparameterized ($\alpha = 1.5$) regimes, and two values of $\kappa$.
The vertical solid line locates $\zeta_{\text{BP}}$.
In the overparameterized regime, $m(\zeta)$ is mathematically defined for $\zeta<\zeta_{\text{BP}}$ but this interval leads to unphysical solutions ($\lambda<0$).
{\bf B.} Analogously, in the Bregman regime, we look for the intersections between $m+q\Lambda/2$ and a dotted horizontal line set at $\kappa$.
Here we show the case of $\alpha=1.5$.
As before, there is a mathematical yet unphysical continuation for $\zeta>\zeta_{\text{BP}}$. For $\zeta$ larger than the critical value setting the denominator of Eq.~\eqref{eq:appendixBregmanVariance} to zero, the variance becomes negative.
In both panels, no physical intersection means that the given regime cannot describe the solution at that capacity.
}
\label{fig:zetacapacity}
\end{center}
\end{figure}

Unlike standard LASSO regression, where $\lambda$ is prescribed~\cite{bayati2011lasso}, here it is not directly specified. 
All the observables are now reduced to functions of $\zeta$, which is found by solving the physical constraint
\begin{equation}
m(\zeta)=\kappa,
\end{equation}
with
\begin{equation}
\lambda=\Sigma\zeta[1-2\alpha Q(\zeta)]\geq0, \quad \Sigma^2\geq0.
\label{eq:appendixLassoPenalty}
\end{equation}
Figure~\ref{fig:zetacapacity}A illustrates the solutions, showing that for $\alpha<1$, $\zeta$ must be positive.
The $\zeta=0$ case corresponds to a zero-threshold limit ($\lambda = 0$) and defines the OLS boundary.
Indeed, Eq.~\eqref{eq:mLASSOGaussian} gives
\begin{equation}
    \kappa = m(\zeta = 0) = \sqrt{\frac{2}{\pi}}
\sqrt{r^2+\frac{\sigma^2\alpha}{1-\alpha}},
\end{equation}
coinciding with Eq.~\eqref{eq:mOLSgaussian}.
This also indicates that no LASSO solution exists for $\kappa>m_\text{OLS}$.
For $\alpha>1$, $\zeta>\zeta_{\text{BP}}$, where $\zeta_{\text{BP}}=Q^{-1}(1/2\alpha)$ corresponds to basis pursuit with $\lambda=0$ and finite $\gamma$, as detailed in Appendix~\ref{sec:AppendixBasisPursuit}.
As before, no solution exists for $\kappa>m(\zeta_{\text{BP}})$.

\subsection{Bregman interpolators}
The auxiliary estimator uses $V(w)=|w|+\Lambda w^2/2$ and $\lambda=\delta$ at fixed $\Lambda>0$. Its proximal map and derivative are
\begin{align}
\hat W&=\frac{S_\gamma(U)}{1+\Lambda\gamma},\\
\operatorname{prox}_{\gamma V}'(U)
 &=\frac{\Theta(|U|-\gamma)}{1+\Lambda\gamma}.
\end{align}
In the limit $\delta\to0^+$ at fixed $\Lambda>0$, the zero-loss condition applied to Eq.~\eqref{eq:g6} imposes $M=r^2/\alpha$, and from Eq.~\eqref{eq:g2} we obtain
\begin{equation}
1+\Lambda\Sigma\zeta=2\alpha Q(\zeta).
\label{eq:relation}
\end{equation}
Notice that we recover the LASSO expressions for $\Lambda = 0$. Indeed, a direct calculation shows that all the observables are rescaled versions of the LASSO results:
\begin{align}
q&=\frac{\Sigma^2[(1+\zeta^2)Q(\zeta)-\zeta\phi(\zeta)]}
 {2\alpha^2Q(\zeta)^2},\\
m&=\frac{\Sigma[\phi(\zeta)-\zeta Q(\zeta)]}{\alpha Q(\zeta)},\\
\mathcal R&=q+r^2\left(1-\frac2\alpha\right),\\
\rho&=1-2Q(\zeta),
\end{align}
and Eq.~\eqref{eq:g4} gives the variance
\begin{equation}
\Sigma^2(\zeta)=
\frac{2\alpha Q(\zeta)^2[r^2(\alpha-1)+\alpha\sigma^2]}
{2\alpha Q(\zeta)^2-[(1+\zeta^2)Q(\zeta)-\zeta\phi(\zeta)]}.
\label{eq:appendixBregmanVariance}
\end{equation}
As before, the previous equations with a prescribed $\Lambda$ correspond to a standard elastic-net problem~\cite{gerbelot2020asymptotic}.
Here instead, all observables are expressed in terms of $\zeta$, and the remaining condition is the self-consistent Bregman relation
\begin{equation}
\Lambda=\frac{2(\kappa-m)}{q}.
\end{equation}
Combining it with Eq.~\eqref{eq:relation} reduces the problem to finding $\zeta$ such that
\begin{equation}
m(\zeta)+\frac{q(\zeta)\Lambda(\zeta)}{2}=\kappa,
\label{eq:appendixBregmanCapacity}
\end{equation}
with $\Lambda\geq0$ and $m<\kappa$.
Effectively, this means $\zeta\in [0,\zeta_{\text{BP}}]$, as shown in Fig.~\ref{fig:zetacapacity}B.
For $\zeta=\zeta_{\text{BP}}$, $\Lambda\to0$ and the solution approaches basis pursuit, discussed in the next section.
For $\zeta\to0$, the capacity diverges and the selected fixed point approaches the minimum $\ell_2$-norm solution, the ridgeless interpolator~\cite{hastie2022surprises}.

\subsection{Basis-pursuit limit\label{sec:AppendixBasisPursuit}}
For $\alpha>1$, the interpolation boundary between LASSO and Bregman regions is defined by the basis-pursuit problem: minimizing $\|w\|_1$ subject to $Xw=y$~\cite{chen2001atomic}.
It corresponds to the limiting case of the LASSO equations under the interpolation condition, $L=0$.
From Eq.~\eqref{eq:lossLASSOGaussian}, this yields
\begin{equation}
    \zeta_{\text{BP}} =Q^{-1}\left(\frac{1}{2\alpha}\right).
\end{equation}
It also corresponds to the $\lambda\to0$ limit of the LASSO regime on the interpolating side (see Eq.~\eqref{eq:appendixLassoPenalty}).
Equivalently, basis pursuit is the limit $\Lambda\to0$ of the Bregman condition~\eqref{eq:relation}.
Both variance formulas, from LASSO and Bregman, give
\begin{equation}
\Sigma_{\text{BP}}^2=
\frac{r^2(\alpha-1)+\alpha\sigma^2}
{2\alpha\zeta_{\text{BP}}[\phi(\zeta_{\text{BP}})-\zeta_{\text{BP}}Q(\zeta_{\text{BP}})]}.
\label{eq:varianceBPGaussian}
\end{equation}
Consequently, the smallest capacity compatible with interpolation is
\begin{equation}
m_{\text{BP}}=2\Sigma_{\text{BP}}
 [\phi(\zeta_{\text{BP}})-\zeta_{\text{BP}}Q(\zeta_{\text{BP}})].
\label{eq:appendixBPCapacity}
\end{equation}
Together with Eq.~\eqref{eq:mOLSgaussian}, this expression defines the critical capacity in the thermodynamic limit shown in Fig.~\ref{fig:criticalCapacity}:
\begin{equation}
    \kappa_c(\alpha)=
    \begin{cases}
    m_{\text{OLS}}(\alpha),&\alpha<1,\\
    m_{\text{BP}}(\alpha),&\alpha>1.
    \end{cases}
\end{equation}

As $\alpha\to1^+$, $\zeta_{\mathrm{BP}}\to0$. With nonzero noise ($\sigma\neq 0$), $\Sigma_{\mathrm{BP}}$ and $m_{\mathrm{BP}}$ diverge, so any finite capacity moves interpolation to $\alpha>1$. In the noiseless case ($\sigma = 0$), both the numerator and denominator vanish in Eq.~\eqref{eq:varianceBPGaussian}, giving $\Sigma_{\mathrm{BP}}\to r$ and $m_{\mathrm{BP}}\to r\sqrt{2/\pi}$ (shown as a dot in Fig.~\ref{fig:criticalCapacity}).
Finally, the fraction of zero weights along the interpolation line is given by 
\begin{equation}
    \rho=1-2Q(\zeta_{\text{BP}})=1-\frac{1}{\alpha},
\end{equation} 
approaching 1 as $\alpha\to\infty$.

\section{Convergence times\label{sec:appendixconvergence}}
In this appendix, we derive the analytical expressions for the late-time dynamics of mirror descent at finite size $N$. We first provide all the derivations in mirror time $s$ and then relate them to the physical time $t$.

The goal is to expand the dynamical equation~\eqref{eq:MDweightsmirrortime} around the unique fixed point $w_\infty$.
To remove analytical discontinuities, we assume that during the late-time dynamics, the signs and the nonzero weight support $S$ have already stabilized, and that the remaining weights are fixed at zero.
All weight vectors and gradients below are restricted to $S$, with $d=|S|$ and $z_i=\operatorname{sign}(w_i)$ for $i\in S$.
Equation~\eqref{eq:MDweightsmirrortime} restricted to $S$ reads
\begin{equation}
\frac{dw}{ds}=-K(w)\nabla_wL_{\mathcal D},
\label{eq:AppendixMDweightsmirrortime}
\end{equation}
where 
\begin{equation}
K(w)=[\nabla_w^2\Psi(w)]_S^{-1}.
\end{equation}
Using the Hessian metric derived in Appendix~\ref{sec:appendixResistor} and the expressions for the Jacobian in Eq.~\eqref{eq:jacobian}, we write
\begin{equation}
    K(w) = \frac{JJ^T}{\Delta} = \frac{\kappa N}{g_0^2}\epsilon A A^T,
\end{equation}
with $A=\mathbb I-wz^T/(\kappa N)$ and $\epsilon = 1-\Vert w\Vert_1/(\kappa N)$.
Notice that $\det A = \epsilon>0$, so $AA^T$ and therefore $K(w)$ are positive definite matrices on $S$.

Since the loss is quadratic, its gradient can be written as
\begin{equation}
    \nabla_wL_\mathcal D = \nabla_wL_\mathcal D(w_\infty)+H_S(w-w_\infty),
\end{equation}
where $H_S=\nabla^2_wL=X_S^TX_S/P$ is the training loss Hessian, determined only by the training data and therefore constant for any value of $w$. 
Here, $X_S$ contains the columns of $X$ indexed by $S$.

\subsection{Interior fixed points: OLS and Bregman}
In the OLS and Bregman regimes, $\epsilon_\infty>0$ and $\nabla_wL_{\mathcal D}(w_\infty)=0$. The leading-order dynamics of $\delta w=w-w_\infty$ are therefore
\begin{equation}
\frac{d\delta w}{ds}=-K_\infty H_S\delta w.
\end{equation}
The mobility $K$ is positive definite on the nonzero entries, so $K_\infty H_S$ is similar to $K_\infty ^{1/2}H_SK_\infty^{1/2}$ and all its eigenvalues are nonnegative.
Convergence is thus dictated by the smallest nonzero eigenvalue.
Moreover, since the signs are fixed,
\begin{equation}
\epsilon-\epsilon_\infty=-\frac{z^T\delta w}{\kappa N},
\end{equation}
showing that $\epsilon$ also relaxes exponentially.

\subsection{Boundary fixed points and normal-tangential motion}
For $\epsilon_\infty=0$, the fixed points lie at the boundary of $\Omega_\kappa$, corresponding to the LASSO regime and its frontier with the interior fixed-point regimes (OLS and Bregman).
To lowest order, this situation leads to a nonlinear anisotropic expansion of the mobility $K(w)$.
Within the nonzero weights, we introduce the unit normal $\hat n = z/\sqrt{d}$ and decompose the weights as
\begin{equation}
w=\frac{\kappa N}{\sqrt d}(1-\epsilon)\hat n+u,
\qquad \hat n^Tu=0,\qquad v=\frac{\sqrt d}{\kappa N}u.
\end{equation}
In the orthonormal basis of the normal direction and the tangent space, the mobility reads
\begin{equation}
K=\frac{\kappa N}{g_0^2}\epsilon
\begin{pmatrix}
\epsilon^2&-\epsilon v^T\\
-\epsilon v&\mathbb I+ v v^T
\end{pmatrix}.
\label{eq:mirrormobilityblocks}
\end{equation}
Analogously, we introduce the normal and tangential components of the gradient, $G_n=\hat n^T\nabla_w L_\mathcal D$ and $G_t = (\mathbb I-\hat n\hat n^T)\nabla_wL_\mathcal D$.
Then, the dynamical equation~\eqref{eq:AppendixMDweightsmirrortime} becomes
\begin{align}
    \frac{d\epsilon}{ds}&=\frac{\sqrt d}{g_0^2}\epsilon^3\left(G_n-\frac{v^TG_t}{\epsilon}\right),\label{eq:dynamicsepsilon}\\
    \frac{du}{ds}&=-\frac{\kappa N}{g_0^2}\epsilon\left[(\mathbb I+vv^T)G_t-\epsilon vG_n\right],\label{eq:dynamicsu}
\end{align}
showing that the tangential deviations relax on a faster scale.
Eliminating their leading-order motion by a time-scale separation leads to
\begin{equation}
G_t\approx\epsilon(\mathbb I+vv^T)^{-1}vG_n=\epsilon\frac{v}{1+\|v\|_2^2}G_n.
\label{eq:gradientrelation}
\end{equation}
Substituting this relation into the normal equation~\eqref{eq:dynamicsepsilon} yields the reduced asymptotic dynamics
\begin{equation}
\frac{d\epsilon}{ds}\approx
\frac{\sqrt d}{g_0^2}
\frac{\epsilon^3}{1+\|\bm v\|_2^2}G_n.
\label{eq:reducedmirrornormal}
\end{equation}
The expression for $G_n$ then depends on whether we are in the bulk of the LASSO regime or at its boundaries, corresponding to the orange region or dashed and solid lines in Fig.~\ref{fig:summary_resistor_perceptron}E, respectively.

\subsubsection{Strict LASSO}
At the fixed point, the $\ell_1$ penalty is active ($\lambda>0$) and the gradient is nonzero, $\nabla_wL_\mathcal D(w_\infty)=-z\lambda/N$, so $G_{n,\infty}<0$.
The reduced Eq.~\eqref{eq:reducedmirrornormal} then becomes
\begin{equation}
\frac{d\epsilon}{ds}\approx-a_s\epsilon^3,\qquad
a_s=\frac{\sqrt d\,|G_{n,\infty}|}{g_0^2(1+\|v_\infty\|_2^2)}>0.
\end{equation}
A direct integration from a finite reference time $s_0$ gives
\begin{equation}
\epsilon(s)\approx
\left[\epsilon(s_0)^{-2}+2a_s(s-s_0)\right]^{-1/2},
\label{eq:mirrorlassoscaling}
\end{equation}
and hence $\epsilon(s)\sim(2a_ss)^{-1/2}$.

\subsubsection{Boundary between LASSO and an interior regime}
Here $\nabla_wL_{\mathcal D}(w_\infty)=0$, so $G_n$ vanishes at the endpoint. The normal and tangential gradient components satisfy
\begin{align}
    G_n&=-\frac{\kappa N}{\sqrt d}H_{nn}\epsilon+H_{nt}(u-u_\infty),\\
    G_t&=-\frac{\kappa N}{\sqrt d}H_{tn}\epsilon+H_{tt}(u-u_\infty),
\end{align}
where we have decomposed the Hessian $H_S$ into the same normal-tangent basis.
The tangential relation implies $u-u_\infty=\mathcal O(\epsilon)$ and thus $G_n=\mathcal O(\epsilon)$. Then, from Eq.~\eqref{eq:gradientrelation} we conclude that $G_t=\mathcal O(\epsilon^2)$ so its order-$\epsilon$ contribution must vanish, giving
\begin{equation}
u-u_\infty
=\frac{\kappa N}{\sqrt d}H_{tt}^{-1}H_{tn}\epsilon
+\mathcal O(\epsilon^2).
\end{equation}
Consequently,
\begin{equation}
    G_n=-\frac{\kappa N}{\sqrt d}h_{\mathrm{eff}}\epsilon+\mathcal O(\epsilon^2),
\end{equation}
with $h_{\mathrm{eff}}=H_{nn}-H_{nt}H_{tt}^{-1}H_{tn}>0$ being the Schur complement of $H_{tt}$ in $H_S$.
To see that this quantity is positive, we recast $h_{\mathrm{eff}}$ as
\begin{equation}
h_{\mathrm{eff}}= \min_c(\hat n+Tc)^TH_S(\hat n+Tc),
\end{equation}
where $T^T\hat n=0$ and $T^TT=I$.
For $H_S$ positive definite, as is the case of Gaussian design matrices, we further have
\begin{align}
(\hat n+Tc)^TH_S(\hat n+Tc)&\geq\lambda_{\min}(H_S)\|\hat n+Tc\|^2\\
&=\lambda_{\min}(H_S)(1+\|c\|^2)\\
&\geq\lambda_{\min}(H_S),
\end{align}
where $\lambda_{\min}$ indicates the smallest eigenvalue. Therefore, $h_{\mathrm{eff}}>0$ and the reduced equation becomes
\begin{equation}
\frac{d\epsilon}{ds}\approx-b_s\epsilon^4,\qquad
b_s=\frac{\kappa N h_{\mathrm{eff}}}{g_0^2(1+\|v_\infty\|_2^2)}>0.
\end{equation}
Direct integration from $s_0$ gives
\begin{equation}
\epsilon(s)\approx
\left[\epsilon(s_0)^{-3}+3b_s(s-s_0)\right]^{-1/3},
\label{eq:mirrorcriticalscaling}
\end{equation}
and thus $\epsilon(s)\sim(3b_ss)^{-1/3}$.

\subsection{Conversion to physical time}
We now express the previous relaxation relations in the original time coordinates. We recall the time transformation introduced in the main text:
\begin{equation}
\frac{ds}{dt}=\eta \kappa N\epsilon,
\label{eq:convergenceclock}
\end{equation}
leading to
\begin{equation}
t-t_0=\frac{1}{\eta \kappa N}\int_{s_0}^{s}\frac{ds'}{\epsilon(s')}.
\end{equation}

\begin{figure*}
\begin{center}
\includegraphics[width=0.9\textwidth]{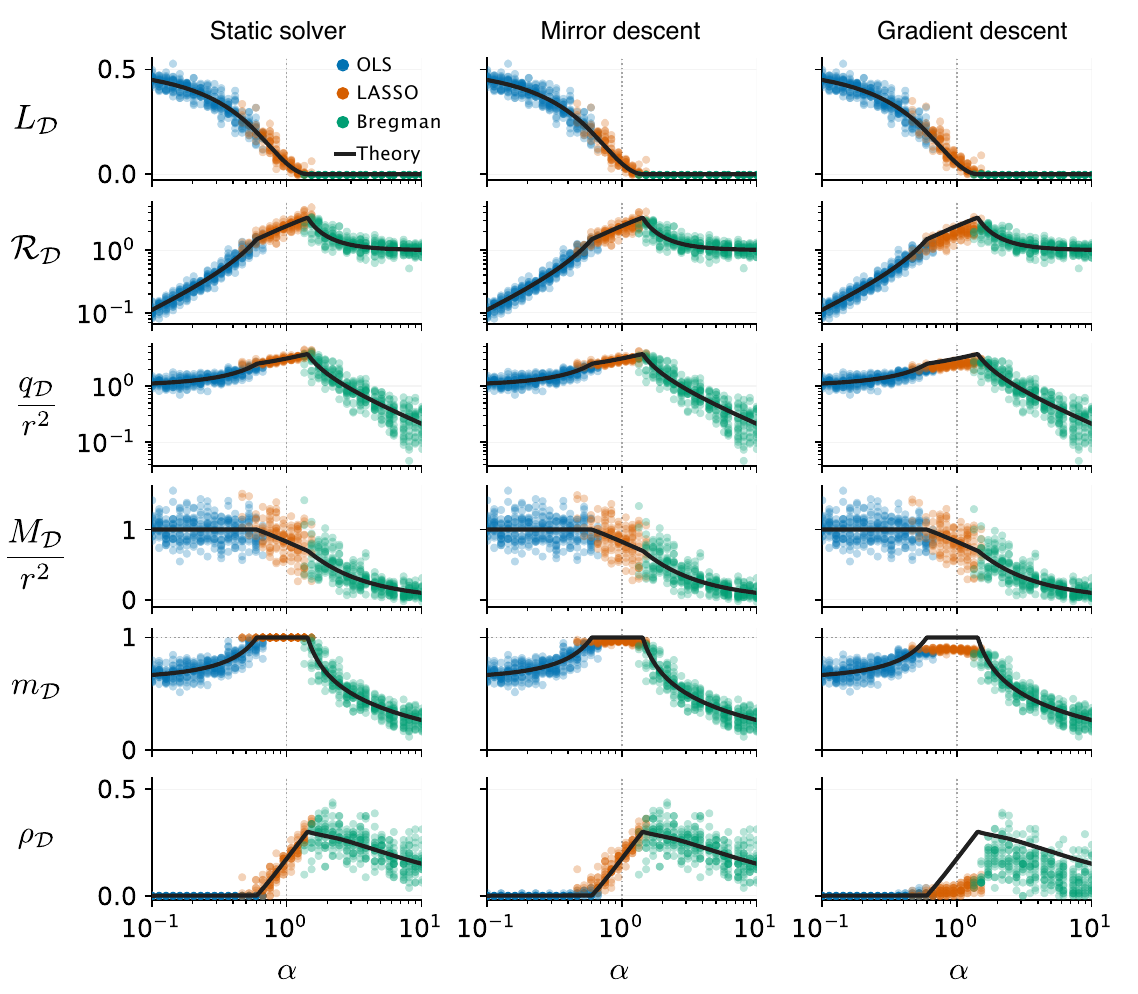} 
\caption{{\bf Static solutions and long-time learning states.}
From top to bottom: training loss $L_\mathcal D$, risk $\mathcal R_\mathcal D$, self-overlap $q_\mathcal D/r^2$, teacher overlap $M_\mathcal D/r^2$, mean absolute weight $m_\mathcal D/\kappa$, and zero-weight fraction $\rho_\mathcal D$, as functions of $\alpha$.
From left to right: results from the static solver, up to $10^6$ iterations of the mirror dynamics in mirror time $s$, and up to $10^6$ iterations of gradient descent dynamics in physical time $t$ under the convention $\text{sign}(g_i=0)=0$.
Both dynamics use zero weights as the initial condition.
All columns use the same datasets as in Fig.~\ref{fig:thermodynamicObservables-numerics}, with $N=80$, $\kappa=1.26$, $r=\sigma=1$, and 20 realizations at each of the 40 $\alpha$ values.
Every point is a realization colored by the static-solution regime, and the black curves are the thermodynamic predictions.
}
\label{fig:SI-comparisonnumerics}
\end{center}
\end{figure*}

For an interior endpoint, $\epsilon\to\epsilon_\infty>0$, so $s\sim\eta \kappa N\epsilon_\infty t$. Exponential relaxation is preserved, with rates multiplied by $\eta \kappa N\epsilon_\infty$. Substituting the two algebraic scalings of Eqs.~\eqref{eq:mirrorlassoscaling} and~\eqref{eq:mirrorcriticalscaling} into the integral gives
\begin{equation}
\begin{aligned}
t&\sim\frac{2\sqrt{2a_s}}{3\eta \kappa N}s^{3/2},
&&\text{LASSO bulk},\\
t&\sim\frac{3(3b_s)^{1/3}}{4\eta \kappa N}s^{4/3},
&&\text{LASSO boundary}.
\end{aligned}
\end{equation}
Inverting these relations yields $\epsilon\sim t^{-1/3}$ and $\epsilon\sim t^{-1/4}$.
Equivalently, applying the chain rule to the reduced equations gives:
\begin{align}
    \frac{d\epsilon}{dt}&\approx-\eta \kappa N a_s\epsilon^4,&\epsilon(t)&\sim(3\eta \kappa N a_st)^{-1/3},\\
    \frac{d\epsilon}{dt}&\approx-\eta \kappa N b_s\epsilon^5,&\epsilon(t)&\sim(4\eta \kappa N b_st)^{-1/4}.
\end{align}

\section{Numerical simulations\label{sec:AppendixNumerics}}

\begin{figure*}
\begin{center}
\includegraphics[width=0.8\textwidth]{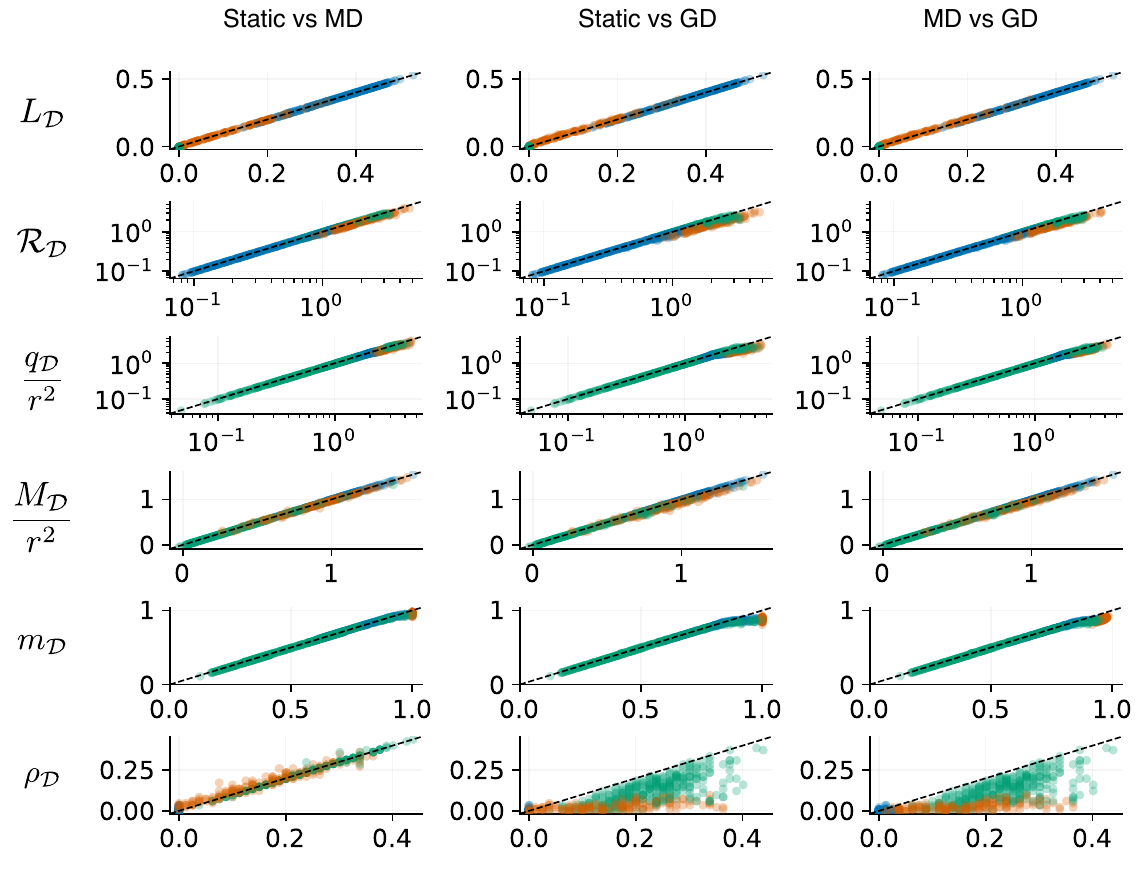} 
\caption{{\bf Paired comparisons of static solutions and learning states.}
Each plot compares the observable indicated by the left label for two different approaches, identified by the top labels.
The horizontal/vertical coordinate pairs are static/MD, static/GD, and MD/GD, from left to right, where MD is mirror descent and GD is gradient descent with $\text{sign}(g_i=0)=0$. 
Dashed lines indicate $y=x$ and colors identify the static-solution regime. 
The plots use the same results shown in Fig.~\ref{fig:SI-comparisonnumerics}.
}
\label{fig:SI-comparisonnumerics-2}
\end{center}
\end{figure*}

Here we describe the three types of numerical simulations used for finite-size systems: a static solver for the fixed-point minimizations listed in Table~\ref{tab:tab1}, including ridgeless regression; a finite-step implementation of the mirror descent dynamics of Eq.~\eqref{eq:mirrorgradientflow}; and a finite-step implementation of the gradient descent dynamics~\eqref{eq:gradientflowg} with discontinuous gradients.
For each realization, we draw independent entries $X_{\mu i}\sim\mathcal N(0,1/N)$, teacher weights $w_i^\star\sim\mathcal N(0,r^2)$, noise $\xi_\mu\sim\mathcal N(0,\sigma^2)$, and set $y=Xw^\star+\xi$.
For each realization, we run the static solver and both dynamics.
Due to finite-size effects, for each realization we prescribe $\alpha$ and $N$, set $P=\max(1,\operatorname{floor} (N/\alpha))$, and report the realized ratio $N/P$.
For the main text, we used $N=80$, $r=\sigma=1$, and $\kappa=1.26,2.56$, with 20 independent realizations at each of the 40 $N/P$ ratios sampled logarithmically between 0.1 and 10.
For the additional results in Appendices~\ref{sec:AppendixComparisonnumerics} and~\ref{sec:AppendixFiniteSize}, we include $N=25,40$ at $\kappa=1.26$.

The static solver computes the zero-initialized mirror fixed point for each dataset. 
For $N\leq P$, we compute the unconstrained least-squares solution according to Eq.~\eqref{eq:OLSestimator} and retain it if $\|w\|_1<\kappa N$.
For $N>P$, we first solve basis pursuit ($\min_{Xw=y}\|w\|_1$) by linear programming to determine whether an interpolator lies inside the $\Omega_\kappa$ ball.
If no unconstrained minimizer lies strictly inside, we minimize $L_{\mathcal D}$ subject to $\|w\|_1\leq \kappa N$.
Otherwise, in the overparameterized regime, we minimize $\Psi(w)$ subject to $Xw=y$. 
In both cases, we use a sequential least-squares programming routine from SciPy~\cite{virtanen2020scipy}.
Additionally, we implement a ridgeless regressor, corresponding to the limit $\kappa\to\infty$.
Here the $N\leq P$ case remains the same, and the overparameterized regime gives $w = (X^T X)^\dagger X^Ty$, with $\dagger$ indicating the Moore-Penrose pseudoinverse.

For the mirror descent dynamics, we use the explicit Euler method in the dual coordinate $\theta$. Numerically, we use the normalized potential $\widetilde\Psi=(\kappa N/g_0^2)\Psi=\|w\|_2^2/(2\epsilon)$ with the correspondingly rescaled dual coordinate $\widetilde\theta$.
Each update is
\begin{align}
\widetilde\theta^{k+1}&=\widetilde\theta^k-h_m\nabla_wL_{\mathcal D}(w^k),\\
w^{k+1}&=\nabla\widetilde\Psi^\star(\widetilde\theta^{k+1}),
\end{align}
with $h_m$ the mirror dynamics step size.
The inverse mirror map is evaluated by the soft-thresholding expression of Eq.~\eqref{eq:appendixsoftthreshold}.

For the gradient descent dynamics with discontinuous gradients, we work with dimensionless gate voltages $\tilde g=(\kappa N/g_0)g$.
Introducing auxiliary variables $\mu^k=\kappa N/(\kappa N+\|\tilde g^k\|_1)$, $w^k=\mu^k \tilde g^k$, and $z^k=\operatorname{sign}(\tilde g^k)$, the update is
\begin{equation}
\tilde g^{k+1}=\tilde g^k-h_g\mu^k
\left[\nabla_wL_{\mathcal D}(w^k)-z^k\frac{(w^k)^T\nabla_wL_{\mathcal D}(w^k)}{\kappa N}\right],
\end{equation}
with $h_g$ the integration step.
We use $\operatorname{sign}(0)=0$ and initialize both $\tilde g^0$ and $\widetilde\theta^0$ at zero. 

For each dynamical simulation, the integration steps are $h_m=0.05/l$ and $h_g=0.02/l$, where $l=\lambda_{\max}(X^TX/P)$ is the largest eigenvalue of the loss Hessian.
The results are recorded every 100 updates and the simulations run for up to $10^6$ iterations or stop early if the following conditions are satisfied for three consecutive recordings:
\begin{itemize}
    \item Projected gradient residual $R^k_{\text{PG}}$ smaller than $10^{-6}$, where
    \begin{equation}
    R^k_{\text{PG}}=\frac{l}{\sqrt N}\left\|w^k-\Pi_{\Omega_\kappa}\left(w^k-\frac{\nabla_wL_{\mathcal D}(w^k)}{l}\right)\right\|_2,
    \end{equation}
    and $\Pi_{\Omega_\kappa}(a)$ is the projection of $a$ onto $\Omega_\kappa$.
    \item Relative weight change $R_w^k$ smaller than $10^{-7}$, where
    \begin{equation}        
    R_w^k=\frac{\|w^k-w^{k-100}\|_2/\sqrt N}{\max\!\left\{1,\|w^k\|_2/\sqrt N\right\}}.
    \end{equation}
    \item Relative loss change $R_L^k$ smaller than $10^{-9}$, where
    \begin{equation}
    R_L^k=\frac{|L_k-L_{k-100}|}{\max\{1,|L_k|\}}.
    \end{equation}
\end{itemize}
The last points recorded are the ones presented as fixed points in the numerical comparisons.

\section{Comparison between static solvers, mirror descent, and gradient descent\label{sec:AppendixComparisonnumerics}}

\begin{figure}
\begin{center}
\includegraphics[width=0.9\columnwidth]{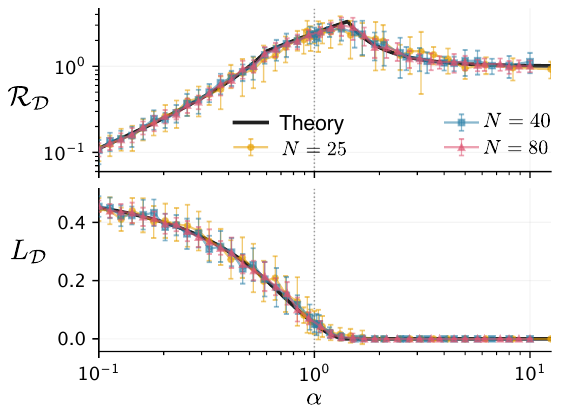} 
\caption{{\bf Finite-size dependence of risk and training loss.}
Risk $\mathcal R$ (top) and training loss $L_{\mathcal D}$ (bottom) for $\kappa=1.26$, $r=\sigma=1$, and $N=25,40,80$. 
Symbols are means over 20 independent realizations of the static solutions, with error bars showing one standard deviation across realizations. The black curves are the thermodynamic predictions.
}
\label{fig:SI}
\end{center}
\end{figure}

\begin{figure}[b]
\begin{center}
\includegraphics[width=\columnwidth]{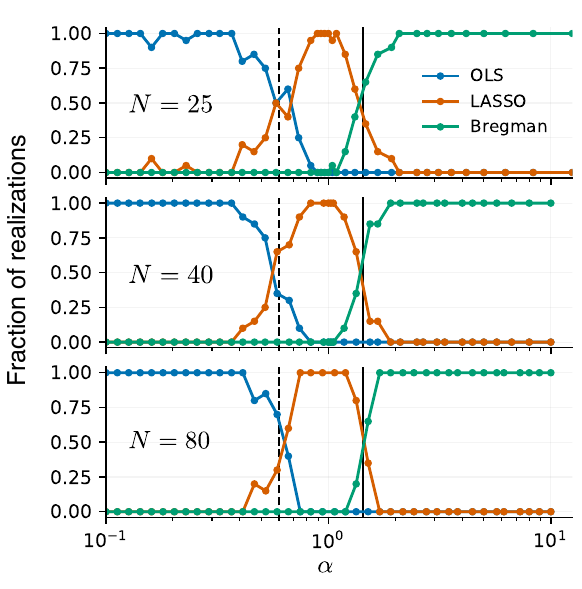} 
\caption{{\bf Finite-size variation in regime selection.}
Fractions of 20 independent realizations classified as OLS (blue), LASSO (orange), or Bregman interpolation (green) at $\alpha$, for $\kappa=1.26$ and $r=\sigma=1$. The classification follows the static solver.
From top to bottom: increasing number of inputs, $N=25,40,80$.
Vertical lines indicate the thermodynamic transitions: OLS to LASSO (dashed) and LASSO to Bregman (solid).
Coexisting regime fractions near a transition reflect sample-to-sample variation in the capacity threshold. The transitions, however, get sharper as the number of inputs increases.
}
\label{fig:SI-finitesizefractions}
\end{center}
\end{figure}

Figures~\ref{fig:SI-comparisonnumerics} and~\ref{fig:SI-comparisonnumerics-2} compare the static minimizations with the last recorded mirror and gate states on the same datasets.
The overall agreement extends the validity of the thermodynamic predictions to finite-size systems simulated for a finite time, even with different extensions of the gradient descent rule.
In general, the largest (yet small) discrepancies between the static solver and the dynamical simulations are found for the LASSO regime, as expected from the algebraic convergence.
In addition, we highlight that the gradient descent dynamics with discontinuous gradients show slower convergence than mirror descent, most likely because the numerical iterations are performed in physical time $t$ instead of $s$.\\

\section{Comparison across finite sizes\label{sec:AppendixFiniteSize}}

Figure~\ref{fig:SI} compares the risk and training loss of the static solutions for $N=25,40,80$ and $\kappa=1.26$, with error bars showing the spread over the 20 realizations per $N/P$ value.
The three system sizes closely follow the theoretical curves from the thermodynamic limit, with smaller variations as the system size increases.
Using the same simulation results, Figure~\ref{fig:SI-finitesizefractions} shows the fractions of datasets assigned to each learning regime.
Near a thermodynamic boundary (vertical lines), different datasets at the same $N/P$ can lie on different sides of their sample-dependent capacity threshold.
As the system size grows, the overlap between different regimes around the thermodynamic boundaries gets smaller.

\bibliography{biblio}

\end{document}